\documentclass[reprint,superscriptaddress,amsmath,
amssymb,twocolumn,aps,pra,nofootinbib]{revtex4-2}

\usepackage{mathtools}
\usepackage{graphicx}
\usepackage{bm}
\usepackage[dvipsnames,svgnames,x11names]{xcolor}
\usepackage[colorlinks=true,linkcolor=blue,citecolor=blue,urlcolor=blue,breaklinks=true]{hyperref}
\usepackage{orcidlink}
\usepackage[T1]{fontenc}
\usepackage{microtype}
\usepackage{comment}
\usepackage{bbm}

\newcommand{\figpanel}[2]{\hyperref[#1]{\ref*{#1}(#2)}}

\newcommand{\D}{\mathcal D}
\newcommand{\W}{\mathcal W}
\newcommand{\Es}{\mathcal E}
\newcommand{\I}{\mathcal I}
\newcommand{\ssub}{\mathrm{ss}}

\begin{document}
\title{Task-dependent optimality in reservoir-engineered quantum batteries}

\author{Tonipe Anuradha\orcidlink{0009-0001-1552-3424}}
\email{anuradhatonipe@gmail.com}
\affiliation{International Centre for Theory of Quantum Technologies, University of Gdańsk, ul. prof. Marii Janion 4, 80-309 Gdańsk, Poland}

\author{Borhan Ahmadi\orcidlink{0000-0002-2787-9321}}
\email{borhan.ahmadi@ug.edu.pl}
\affiliation{International Centre for Theory of Quantum Technologies, University of Gdańsk, ul. prof. Marii Janion 4, 80-309 Gdańsk, Poland}

\author{Adam Miranowicz\orcidlink{0000-0002-8222-9268}}
\email{adam.miranowicz@amu.edu.pl}
\affiliation{Institute of Spintronics and Quantum Information,
Faculty of Physics and Astronomy, Adam Mickiewicz University, 61-614 Pozna\'n, Poland}

\author{Paweł Horodecki\orcidlink{0000-0002-3233-1336}}
\email{pawel.horodecki@ug.edu.pl}
\affiliation{International Centre for Theory of Quantum Technologies, University of Gdańsk, ul. prof. Marii Janion 4, 80-309 Gdańsk, Poland}
\date{\today}

\begin{abstract}
We study how the optimal coupling of a harmonic charger and battery depends on the charging task when both couple to local and common vacuum reservoirs. We derive an exact bound for stationary extractable work for a constant coherent drive. With equal local losses, the bound is reached when the charger and battery form a state that is dark to the common reservoir. The spectral decay rate is largest from the exceptional point (EP) onward, and on resonance, when collective loss exceeds local loss,  the battery’s stationary ergotropy is highest at the EP within this range. For unequal local losses, the EP, perfect nonreciprocity, collective darkness, and the stationary optimum generally occur at four different couplings.
We also derive tight bounds on how much input drive energy can be converted into battery ergotropy and how much excitation is lost to the reservoirs while charging to a target ergotropy at a given time. The bounds hold for arbitrary Hamiltonian charger control, and we construct explicit coherent pulses that approach both limits simultaneously. Our results show that different couplings serve different charging tasks. Stationary storage and charging to a target at a given time generally select different couplings. The EP, often singled out as optimal, can be favored under the constraint of the largest spectral decay rate.
\end{abstract}
\maketitle

\section{Introduction}
A quantum battery stores energy that can later be extracted as work~\cite{PhysRevE.87.042123,Campaioli2024,ferraro2026opportunities,ahmadi2026Amplifier,Hu2026Superconducting}. The maximum work that can be extracted by a unitary operation is called ergotropy~\cite{Allahverdyan2004}. In many charging schemes, an auxiliary system, the charger, mediates the transfer of energy from an external source to the battery~\cite{Andolina2018,Farina2019,Ahmadi2026ChiralSqueezing}. In the presence of losses, the connection between the charger and the battery influences the energy that reaches the battery and the energy that is lost in the process. Therefore, a useful protocol must balance charging time, storage, and source energy. Time-dependent control of the charging fields offers a further way to improve this  balance~\cite{Mazzoncini2023,Darsheshdar2026,Evangelakos2025Control,Yang2026PulseControl}.

An attractive approach is to couple the charger and battery to a common reservoir. Interference between the coherent and reservoir-mediated interactions can remove the influence of one system on the other, giving rise to nonreciprocal dynamics~\cite{Metelmann2015,Metelmann2017,Liu2026SqueezingNonreciprocity}. In bosonic batteries, this mechanism enhances stationary energy storage compared with reciprocal charging~\cite{Ahmadi2024}. Common reservoirs can also improve storage by redistributing excitation between the two systems~\cite{Ahmadi2025,Song2026,Dias2026DissipationPumping,Hu2025Wireless}. Related studies have explored dissipative mode selection in driven batteries~\cite{Ahmadi2026Phase} and the use of dark states to protect stored energy~\cite{Percin2026,Lu2025Topological,Jiang2026WirelessCoherence}. The relation between spectral decay and charging has also been studied in a three-level battery~\cite {Zhou2026}.
More recently, a trapped-ion experiment reported maximum charging power at an exceptional point (EP)~\cite{Zhang2026}, where both the eigenvalues and the eigenvectors of the dynamical matrix coalesce~\cite{Miri2019}. In that experiment, the charger and battery lose excitation only through the shared reservoir, and the EP coincides with perfect nonreciprocity. We go beyond the regime of those observations and find that, with unequal local losses, the EP, perfect nonreciprocity, collective darkness, and the stationary optimum generally occur at \emph{four} different couplings.

We note that EPs of dissipative systems are usually identified as
spectral degeneracies of effective non-Hermitian Hamiltonians. This approach, however, ignores the effect of quantum
jumps. A full description of the quantum dynamics, including
quantum jumps, can be based on a master equation, for which EPs
are defined as the corresponding degeneracies of the Liouvillian
rather than of a non-Hermitian Hamiltonian~\cite{Minganti2019}.
Here, we instead calculate the EPs of the dynamical (drift) matrix
of the Heisenberg--Langevin equations for the mean fields. Because
these equations are equivalent to the first-order moment equations
derived from the full master equation, this approach is consistent
with the inclusion of quantum jumps. It has also been applied to
two-mode~\cite{Wang2019,Perina2022,Wakefield2024} and
multimode~\cite{Perina2022,Thapliyal2025,Perina2025} systems
described by quadratic Hamiltonians, including self-squeezing and
cross-squeezing terms. For such systems, the equations for the
field-operator moments up to any given order form a finite closed
set~\cite{Perina2022,Perina2025}. Note that, in the absence of
damping and amplification, the Hamiltonian is Hermitian, and
neither the Hamiltonian nor the corresponding Liouvillian exhibits
EPs. Nevertheless, EPs can still occur in the dynamical matrices
of the Heisenberg--Langevin equations, which can remain
non-Hermitian owing to the squeezing
terms~\cite{Wang2019,Perina2022,Wakefield2024}.

Making the transfer of energy directional does not always maximize the energy stored in the battery. Sreekanth et al.~\cite{Sreekanth2026} showed that, for weakly driven interacting-qubit batteries with local and collective dissipation, the stationary optimum lies away from complete nonreciprocity, at a coupling set by the local and collective loss rates.
This raises the question of how one should choose the coupling for a given charging task. At collective darkness, the fields emitted into the common reservoir cancel. At perfect nonreciprocity, the backward coupling vanishes. At an EP, eigenvalues and their corresponding eigenvectors coalesce. These are distinct physical conditions. Configurations with the same spectral decay rate can store different amounts of energy. They can also require different excitation inputs and different charging times to reach the same target.

We study these distinctions in a two-mode bosonic model with local and collective loss. We first derive an upper bound on stationary ergotropy for arbitrary coherent coupling and detunings. When the local loss rates are equal, a state that is dark to the common reservoir attains the bound. The optimal coupling coincides with the weak-drive result of Ref.~\cite{Sreekanth2026}, but here it is exact at any drive strength. We then characterize the trade-off between storage and spectral decay and compare the couplings that optimize stationary storage, minimize the input needed to reach a target, or minimize the time needed to reach it.
Our main finite-time result gives exact lower bounds on both the net excitation input and the total excitation lost to the reservoirs when the battery must reach a given ergotropy at a specified time. These bounds hold for arbitrary Hamiltonian control of the charger and remarkably, as we show, coherent pulse shaping alone can approach both of them simultaneously. At fixed forward coupling, the short-time limit yields the exact leading-order input and dissipation costs of fast charging. Finally, we identify the static coupling that minimizes both the input and the dissipation.

The paper is organized as follows. In Sec.~\ref{sec:model}, we introduce the model and the figures of merit. In Sec.~\ref{sec:steadystate}, we derive the stationary bound and study the trade-off between storage and spectral decay, for equal and unequal local losses. In Sec.~\ref{sec:constant_drive}, we study charging to a target ergotropy with a constant drive. In Sec.~\ref{sec:bounds}, we derive the finite-time bounds on the input and dissipation and the optimal static coupling. In Sec.~\ref{sec:tasks}, we compare the charging tasks and the meaning of optimality. In Sec.~\ref{sec:experiment}, we discuss an experimental implementation with trapped ions, and Sec.~\ref{sec:summary} summarizes our results. 
Details of the derivations are given in the Appendixes.

\section{Model and charging resources}
\label{sec:model}
\begin{figure}[t]
\centering
\includegraphics[width=\linewidth]{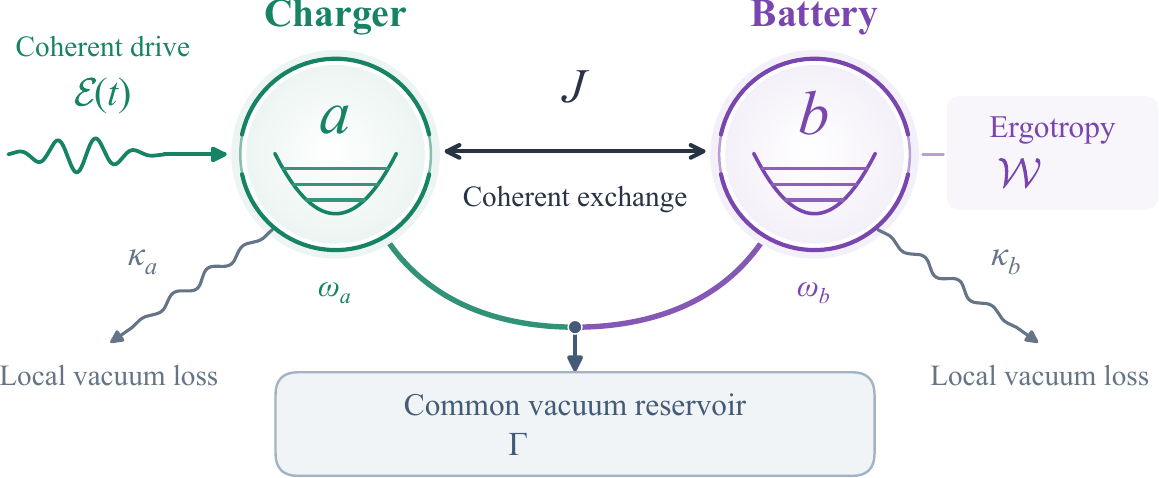}
\caption{\label{fig:setting}
Reservoir-engineered charger--battery setting.
A coherent field $\mathcal E(t)$ drives the harmonic charger $a$, which
exchanges excitations with the harmonic battery $b$ through a static
complex coupling $J$.
The modes undergo independent local vacuum losses at rates $\kappa_a$
and $\kappa_b$ and share a collective loss channel
$\Gamma\mathcal D[a+b]$.
The battery ergotropy $\mathcal W_b(T)$ is evaluated at the end of charging.}
\end{figure}

We consider a harmonic charger $a$ and battery $b$ with bare frequencies $\omega_a$ and $\omega_b$, respectively (as illustrated in Fig.~\ref{fig:setting}). The external source acts only on the charger. In a frame rotating at a fixed carrier frequency $\omega_L$, we set $\hbar=1$ and write the Hamiltonian as
\begin{equation}
H(t)=H_a(t)+\delta_b b^\dagger b+Ja^\dagger b+J^*b^\dagger a,
\label{eq:H}
\end{equation}
where $H_a(t)$ acts only on the charger, $\delta_b=\omega_b-\omega_L$, and $J$ is a static complex coupling. When deriving the finite-time input bound, we allow any charger Hamiltonian for which the master equation has a regular finite-energy solution on the charging interval, with absolutely continuous, finite occupations and a well-defined integrated input. Our explicit charging protocols use only a coherent drive of complex amplitude $\Es(t)$, so that
\begin{equation}
H_a(t)=\delta_a a^\dagger a+\Es(t)a+\Es^*(t)a^\dagger,
\label{eq:coh}
\end{equation}
with $\delta_a=\omega_a-\omega_L$.

Both modes couple to local and common vacuum reservoirs. Their master equation is
\begin{equation}
\dot\rho={}-i[H(t),\rho]+\kappa_a\D[a]\rho
+\kappa_b\D[b]\rho
+\Gamma\D[a+b]\rho,
\label{eq:gksl}
\end{equation}
where $\D[o]\rho=o\rho o^\dagger-\{o^\dagger o,\rho\}/2$. Here $\kappa_a,\kappa_b>0$ are the local loss rates and $\Gamma>0$ is the common-reservoir rate. The common reservoir couples to the sum of the fields, allowing them to interfere in the dissipative channel. For later use, we define
\begin{equation}
\begin{aligned}
r&=\frac{\Gamma}{2},\quad \gamma_{a,b}=\frac{\kappa_{a,b}+\Gamma}{2},\quad
\Delta=\gamma_a\gamma_b-r^2>0.
\end{aligned}
\label{eq:defs}
\end{equation}
We start from the joint vacuum. The energy stored in the battery at time $t$ is $E_b(t)=\omega_b n_b(t)$, where $n_b=\langle b^\dagger b\rangle$. Not all of this energy is necessarily available as work. We therefore use the ergotropy~\cite{Allahverdyan2004}, defined with respect to the bare battery Hamiltonian $H_b=\omega_b b^\dagger b$,
\begin{equation}
\W_b=\operatorname{Tr}(H_b\rho_b)-
\inf_{U_b}\operatorname{Tr}(H_bU_b\rho_b U_b^\dagger),
\label{eq:erg}
\end{equation}
where $\rho_b=\operatorname{Tr}_a\rho$ and $U_b$ is a battery-only unitary. Thus $0\le\W_b\le E_b$. We evaluate the ergotropy at the end of charging. The energetic cost of decoupling the battery and implementing extraction is not included.

With the coherent drive in Eq.~\eqref{eq:coh}, the joint state remains a product of coherent states: after displacement by $\alpha=\langle a\rangle$ and $\beta=\langle b\rangle$, passive hopping and vacuum loss leave the joint vacuum unchanged. All battery energy is then extractable by displacement, so $E_b=\W_b=\omega_b|\beta|^2$. For a general $H_a(t)$, including non-Gaussian controls, we use Eq.~\eqref{eq:erg}.

To compare the energetic cost of preparing different battery states, we count the net number of excitations supplied by the charger control up to time $T$,

\begin{equation}
\I(T)= \int_{0}^{T} dt \frac{ d \langle a^\dagger a \rangle_{\rho_t}}{dt} = i \int_0^T dt\,\langle[H_a(t),a^\dagger a]\rangle_{\rho_t} ,
\label{eq:input}
\end{equation}
which comes from the fact that here the mean number of excitations is time dependent due to the state evolution, i.e., $\langle a^\dagger a \rangle=\mathrm{Tr}( a^\dagger a \rho_t)$.

For the coherent drive, the integrand is $-2\operatorname{Im}[\Es(t)\alpha(t)]$. Negative input represents excitation returned to the drive and is credited in the net quantity. In our resonant examples $\omega_L=\omega_b=1$. For general time-dependent controls, Eq.~\eqref{eq:input} measures excitation injection, not full thermodynamic work. Envelope modulation, frequency tuning, switching, reservoir engineering, and reset costs are not included.

\section{Steady-state optimality and exceptional points}
\label{sec:steadystate}
\subsection{Unrestricted stationary bound}
We first ask how much extractable energy a constant coherent drive can store in the battery. From Eqs.~\eqref{eq:coh} and~\eqref{eq:gksl}, the mean amplitudes obey
\begin{equation}
\begin{aligned}
\dot\alpha&=-(\gamma_a+i\delta_a)\alpha-(r+iJ)\beta-i\Es^*,\\
\dot\beta&=-(\gamma_b+i\delta_b)\beta-(r+iJ^*)\alpha.
\end{aligned}
\label{eq:mean}
\end{equation}
Here $r+iJ^*$ transfers the charger field to the battery and $r+iJ$ acts in the opposite direction. We call them the forward and backward couplings.
Since $\Delta>0$, the Hermitian part of the drift matrix is negative definite, so the steady state is unique for any $J$ and detunings. Setting $\dot\alpha=\dot\beta=0$ gives
\begin{equation}
\begin{aligned}
\alpha_{\ssub}&=\frac{-i\Es^*(\gamma_b+i\delta_b)}{(\gamma_a+i\delta_a)(\gamma_b+i\delta_b)-(r+iJ)(r+iJ^*)},\\
\beta_{\ssub}&=\frac{i\Es^*(r+iJ^*)}{(\gamma_a+i\delta_a)(\gamma_b+i\delta_b)-(r+iJ)(r+iJ^*)}.
\end{aligned}
\label{eq:ss}
\end{equation}
The battery is in a coherent state, so all its energy is extractable, $\W_b^{\ssub}=\omega_b|\beta_{\ssub}|^2$. With $J=|J|e^{i\theta_J}$, Eq.~\eqref{eq:ss} gives
\begin{equation}
\begin{split}
&\W_b^{\ssub}(|J|,\theta_J,\delta_a,\delta_b)\\
&=\frac{\omega_b|\Es|^2\bigl(r^2+|J|^2+2r|J|\sin\theta_J\bigr)}
{\bigl(\Delta+|J|^2-\delta_a\delta_b\bigr)^2
+\bigl(\gamma_a\delta_b+\gamma_b\delta_a-2r|J|\cos\theta_J\bigr)^2}.
\end{split}
\label{eq:Wss_polar}
\end{equation}
The largest value of Eq.~\eqref{eq:Wss_polar} over $|J|$, $\theta_J$, and the detunings follows most directly from excitation balance. Multiplying Eq.~\eqref{eq:mean} by $\alpha^*$ and $\beta^*$ and adding the real parts in the steady state, the coupling and detuning terms drop out, and using $\mathrm{Re}(\alpha_{\ssub}^*\beta_{\ssub})\ge-|\alpha_{\ssub}||\beta_{\ssub}|$ and $-\mathrm{Im}(\Es\alpha_{\ssub})\le|\Es||\alpha_{\ssub}|$ gives
\begin{equation}
\gamma_a|\alpha_{\ssub}|^2+\gamma_b|\beta_{\ssub}|^2
-2r|\alpha_{\ssub}||\beta_{\ssub}|\le|\Es|\,|\alpha_{\ssub}|,
\label{eq:ss_balance_bound}
\end{equation}
and, since $\gamma_a|\alpha_{\ssub}|^2+\gamma_b|\beta_{\ssub}|^2\ge2\sqrt{\gamma_a\gamma_b}\,|\alpha_{\ssub}||\beta_{\ssub}|$,
\begin{equation}
\W_b^{\ssub}\le\frac{\omega_b|\Es|^2}{4\bigl(\sqrt{\gamma_a\gamma_b}-r\bigr)^2}.
\label{eq:global}
\end{equation}
This bound holds for every coupling and detuning, but Eq.~\eqref{eq:Wss_polar} reaches it only when the inequalities above become equalities, that is, when $\beta_{\ssub}=-\sqrt{\gamma_a/\gamma_b}\,\alpha_{\ssub}$ with $\Es\alpha_{\ssub}$ negative imaginary. The battery equation then gives $r+iJ^*=\sqrt{\gamma_a\gamma_b}\,(1+i\delta_b/\gamma_b)$, and the charger equation requires $\delta_a=\gamma_a\delta_b/\gamma_b$.
Reaching the bound of Eq.~\eqref{eq:global} on resonance, i.e., $\delta_a=\delta_b=0$, requires $J=i|J_{\rm opt}|$, where the stationary optimum is
\begin{equation}
|J_{\rm opt}|=\sqrt{\gamma_a\gamma_b}-r.
\label{eq:unequalopt}
\end{equation}
Away from resonance, the bound is also reached when the phase and the detunings are tuned together,
\begin{equation}
\begin{aligned}
|J|\sin\theta_J&=\sqrt{\gamma_a\gamma_b}-r,\\
\frac{\delta_a}{\gamma_a}=\frac{\delta_b}{\gamma_b}&=\frac{|J|\cos\theta_J}{\sqrt{\gamma_a\gamma_b}},
\end{aligned}
\label{eq:ss_phase_detuning}
\end{equation}
which requires $|J|\ge|J_{\rm opt}|$,  since $\sin\theta_J\le1$. Weaker couplings cannot reach the bound. For them, the steady-state battery equation gives $|\beta_{\ssub}|/|\alpha_{\ssub}|=|r+iJ^*|/|\gamma_b+i\delta_b|\le(r+|J|)/\gamma_b$, which is smaller than the required $\sqrt{\gamma_a/\gamma_b}$. The bound on $|\beta_{\ssub}|$ that follows from Eq.~\eqref{eq:ss_balance_bound} increases with this ratio, so their largest ergotropy is obtained when the ratio is largest, that is, on resonance with $J=i|J|$. Combining the two regimes,
\begin{equation}
\max_{\theta_J,\,\delta_a,\,\delta_b}\W_b^{\ssub}
=\begin{cases}
\dfrac{\omega_b|\Es|^2(r+|J|)^2}{(\Delta+|J|^2)^2}, & |J|\le|J_{\rm opt}|,\\[3mm]
\dfrac{\omega_b|\Es|^2}{4\bigl(\sqrt{\gamma_a\gamma_b}-r\bigr)^2}, & |J|\ge|J_{\rm opt}|.
\end{cases}
\label{eq:Wss_maxJ}
\end{equation}

The first branch is Eq.~\eqref{eq:Wss_polar} on resonance with $J=i|J|$, and the second is reached with the phase and detunings of Eq.~\eqref{eq:ss_phase_detuning}. The overall maximum, Eq.~\eqref{eq:global}, is then reached for all $|J|\ge|J_{\rm opt}|$, and at the smallest of these couplings, $J=i|J_{\rm opt}|$, it requires resonant modes. 
Equation~\eqref{eq:unequalopt} coincides with the weak-drive optimum of Ref.~\cite{Sreekanth2026} when the local rates used there are identified with $\kappa_{a,b}$, and $J=i|J|$ corresponds to the Dzyaloshinskii--Moriya coupling in that work. The agreement is expected, since a weakly driven qubit responds linearly. In the harmonic model, however, Eq.~\eqref{eq:unequalopt} is exact for any constant drive, Eq.~\eqref{eq:Wss_maxJ} also covers detunings, which are not considered there, and all stored energy is extractable, unlike for qubits.
Appendix~\ref{app:reservoir} shows that the shared reservoir moves the optimal coupling rather than raising the optimum, and compares its role with that in Ref.~\cite{Sreekanth2026}.
From here on, we take resonant modes, unless stated otherwise. To see the physical meaning of this optimum, we now take equal local losses, $\kappa_a=\kappa_b=\kappa$, and resonant modes, $\delta_a=\delta_b=0$, so that $\gamma_a=\gamma_b\equiv\gamma$. For $J=i|J|$, Eq.~\eqref{eq:mean} reads
\begin{equation}
\begin{aligned}
\dot\alpha&=-\frac{\kappa}{2}\alpha+|J|\beta-r(\alpha+\beta)-i\Es^*,\\
\dot\beta&=-\frac{\kappa}{2}\beta-|J|\alpha-r(\alpha+\beta).
\end{aligned}
\label{eq:cancel}
\end{equation}
These equations show two cancellations. Choosing $|J|=r$ removes the $\beta$ term from the charger equation while the forward coupling stays nonzero. At this point of perfect nonreciprocity the battery has no influence on the charger at any time, which is the nonreciprocal case of Ref.~\cite{Ahmadi2024}, since $r=\Gamma/2$. The second cancellation, of the two fields in the common reservoir, appears only in the steady state. Solving Eq.~\eqref{eq:cancel} with $\dot\alpha=\dot\beta=0$ gives
\begin{equation}
\begin{aligned}
\alpha_{\ssub}&=\frac{-i\Es^*\gamma}{\gamma^2+|J|^2-r^2},\\
\beta_{\ssub}&=\frac{i\Es^*(|J|+r)}{\gamma^2+|J|^2-r^2},\\
\W_b^{\ssub}(|J|)&=\frac{\omega_b|\Es|^2(|J|+r)^2}{(\gamma^2+|J|^2-r^2)^2}.
\end{aligned}
\label{eq:stationary}
\end{equation}
For equal losses, Eq.~\eqref{eq:unequalopt} gives the optimal coupling $|J|=\kappa/2$, where the two amplitudes become equal and opposite,
\begin{equation}
\beta_{\ssub}=-\alpha_{\ssub}=\frac{i\Es^*}{\kappa}.
\end{equation}
The steady state is the product of coherent states $|\alpha_{\ssub}\rangle\otimes|\beta_{\ssub}\rangle$, so $\Gamma\langle(a+b)^\dagger(a+b)\rangle_{\ssub}=\Gamma|\alpha_{\ssub}+\beta_{\ssub}|^2=0$. The common reservoir is not excited, and the state is dark. This dark point gives the largest ergotropy for equal local losses at any nonzero drive,
\begin{equation}
|J_{\rm dark}|=\frac{\kappa}{2},\qquad
\W_{b,\max}^{\ssub}=\frac{\omega_b|\Es|^2}{\kappa^2}.
\label{eq:dark}
\end{equation}
This maximum does not depend on $\Gamma$, because the common reservoir no longer removes the excitation stored in the steady state. Local losses remain, and the common reservoir still affects the charging dynamics.

\begin{figure}[tbp]
\centering
\includegraphics[width=1\linewidth]{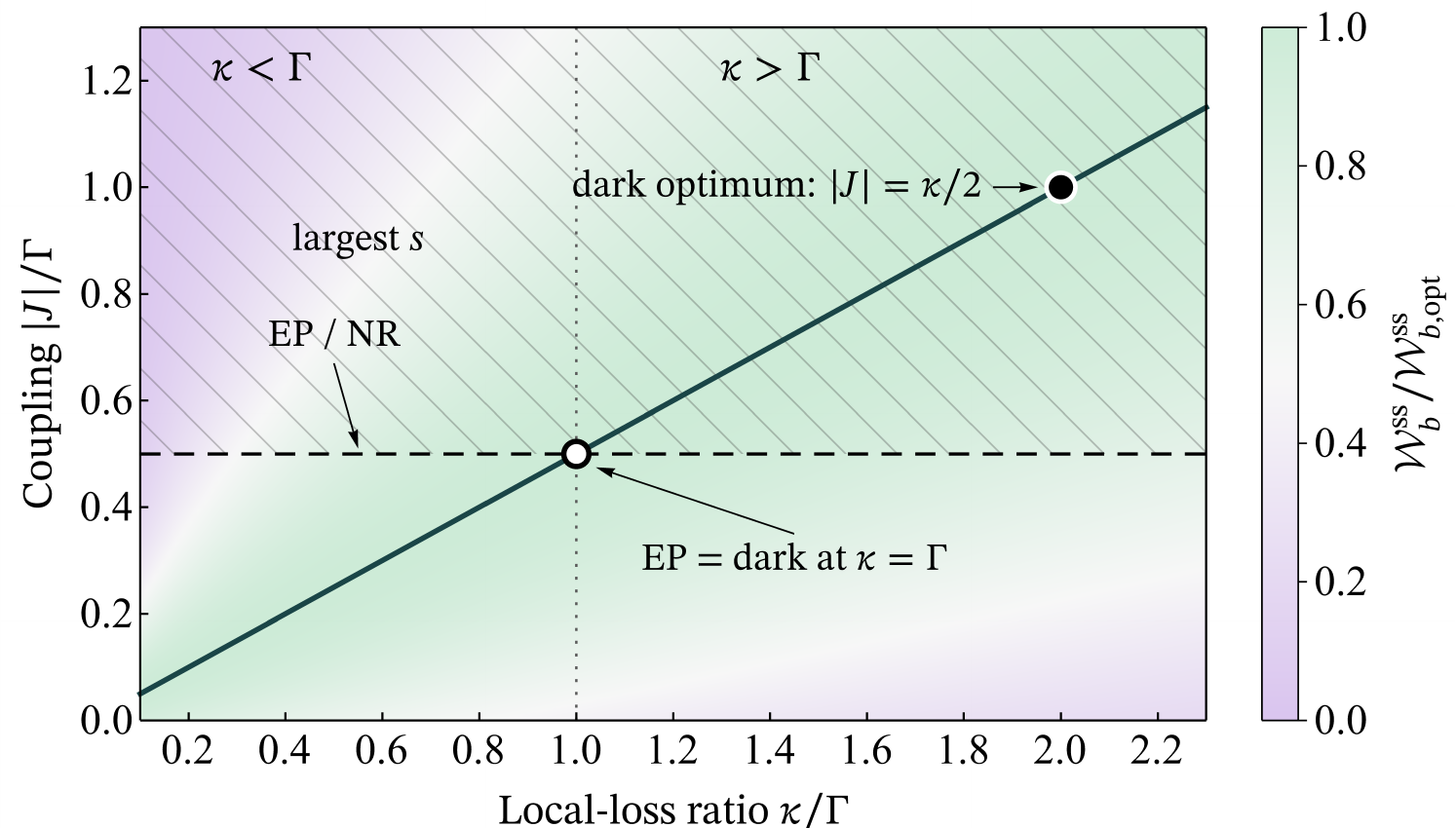}
\caption{\label{fig:heat}Stationary ergotropy, normalized by its maximum at each $\kappa$, versus $\kappa/\Gamma$ and $|J|/\Gamma$ for equal local losses, resonance, and $J=i|J|$. The diagonal marks the dark optimum $|J|=\kappa/2$, and the horizontal line marks perfect nonreciprocity and the EP, above which the hatched lines mark the largest spectral decay rate $s$. Left of $\kappa=\Gamma$ the decay constraint selects the EP, and right of it the dark point is optimal for both. The open and filled circles mark $\kappa=\Gamma$, where the two coincide, and the dark optimum at $\kappa/\Gamma=2$, respectively.}
\end{figure}

\subsection{Trade-off between stationary storage and spectral decay}
\label{sec:tradeoff}
The stationary optimum does not indicate how quickly the steady state is approached. The drift eigenvalues of Eq.~\eqref{eq:cancel},
\begin{equation}
\lambda_\pm=-\gamma\pm\sqrt{r^2-|J|^2},
\label{eq:eigen}
\end{equation}
coalesce together with their eigenvectors at $|J|=r$, so perfect nonreciprocity coincides with an EP. The spectral decay rate, that is, the decay rate of the slowest mode, $s=-\max(\operatorname{Re}\lambda_+,\operatorname{Re}\lambda_-)$, is therefore
\begin{equation}
s(|J|)=\begin{cases}
\gamma-\sqrt{r^2-|J|^2},&0\le |J|<r,\\
\gamma,&|J|\ge r.
\end{cases}
\label{eq:decay}
\end{equation}
It increases up to the EP and then stays at its largest value, $s_{\max}=\gamma$. Since the stationary ergotropy of Eq.~\eqref{eq:stationary} decreases above the dark point $|J|=\kappa/2$, its maximum on the branch of largest spectral decay rate, $|J|\ge r$, lies at
\begin{equation}
|J_{\rm opt}^{(s_{\max})}|=\frac{\max(\kappa,\Gamma)}{2}.
\label{eq:fixed}
\end{equation}
For $\kappa<\Gamma$, the dark point lies below the EP and stores more but decays more slowly, so the decay constraint selects the EP. For $\kappa>\Gamma$, the dark point lies above the EP and stores more at the same spectral decay rate. The two points coincide only at $\kappa=\Gamma$, since the stationary collective field at the EP is $(\kappa-\Gamma)\alpha_{\ssub}/(\kappa+\Gamma)$. Figure~\ref{fig:heat} shows this. The ridge of maximal ergotropy follows the dark line and enters the branch of largest spectral decay rate only for $\kappa>\Gamma$. It is therefore the decay constraint, not an energetic advantage, that selects the EP.

More generally, the two objectives, maximizing $\W_b^{\ssub}$ and  $s$, define a Pareto trade-off.  A coupling is Pareto optimal if neither can be improved without reducing the other. For $\kappa<\Gamma$, Eq.~\eqref{eq:stationary} peaks at the dark point and Eq.~\eqref{eq:decay} saturates at the EP, so only the couplings between them are Pareto optimal,
\begin{equation}
\frac{\kappa}{2}\le |J|\le\frac{\Gamma}{2},\quad \kappa<\Gamma.
\label{eq:spectralpareto}
\end{equation}
For $\kappa\ge\Gamma$, the dark point maximizes both the stationary ergotropy and $s$. In either case it stores at least as much as the EP,
\begin{equation}
\frac{\W_{\rm dark}^{\ssub}}{\W_{\rm EP}^{\ssub}}=
\left[\frac{(\kappa+\Gamma)^2}{4\kappa\Gamma}\right]^2\ge1,
\label{eq:darkratio}
\end{equation}
for example, $26.6\%$ more at $\kappa/\Gamma=2$, at the same decay rate.
The rate $s$ describes only the asymptotic relaxation, not the time needed to reach a given fraction of the stationary ergotropy. Equal $s$ does not imply equal charging times, because at the EP the dynamics contains a term proportional to $te^{-\gamma t}$, while above it the dynamics oscillates. If one asks instead when the ergotropy stays above 90\% of its stationary value, a coupling above the EP is fastest. For $\kappa=0.5\Gamma$, this takes $\Gamma t\approx10.4$ at the dark point, 6.3 at the EP, and 1.2 at $|J|\approx1.66\Gamma$, which keeps only 12\% of the dark-point ergotropy. For $\kappa=2\Gamma$, the dark point ($\Gamma t\approx2.2$) is still faster than the EP (3.1), but $|J|\approx3.2\Gamma$ reaches 90\% at $\Gamma t\approx0.6$ with 37\% of the dark-point ergotropy. The trade-off between storage and speed therefore persists for all $\kappa$, and the charging dynamics must be followed to compare actual preparation times.

\begin{figure*}[t]
\includegraphics[width=0.49\textwidth]{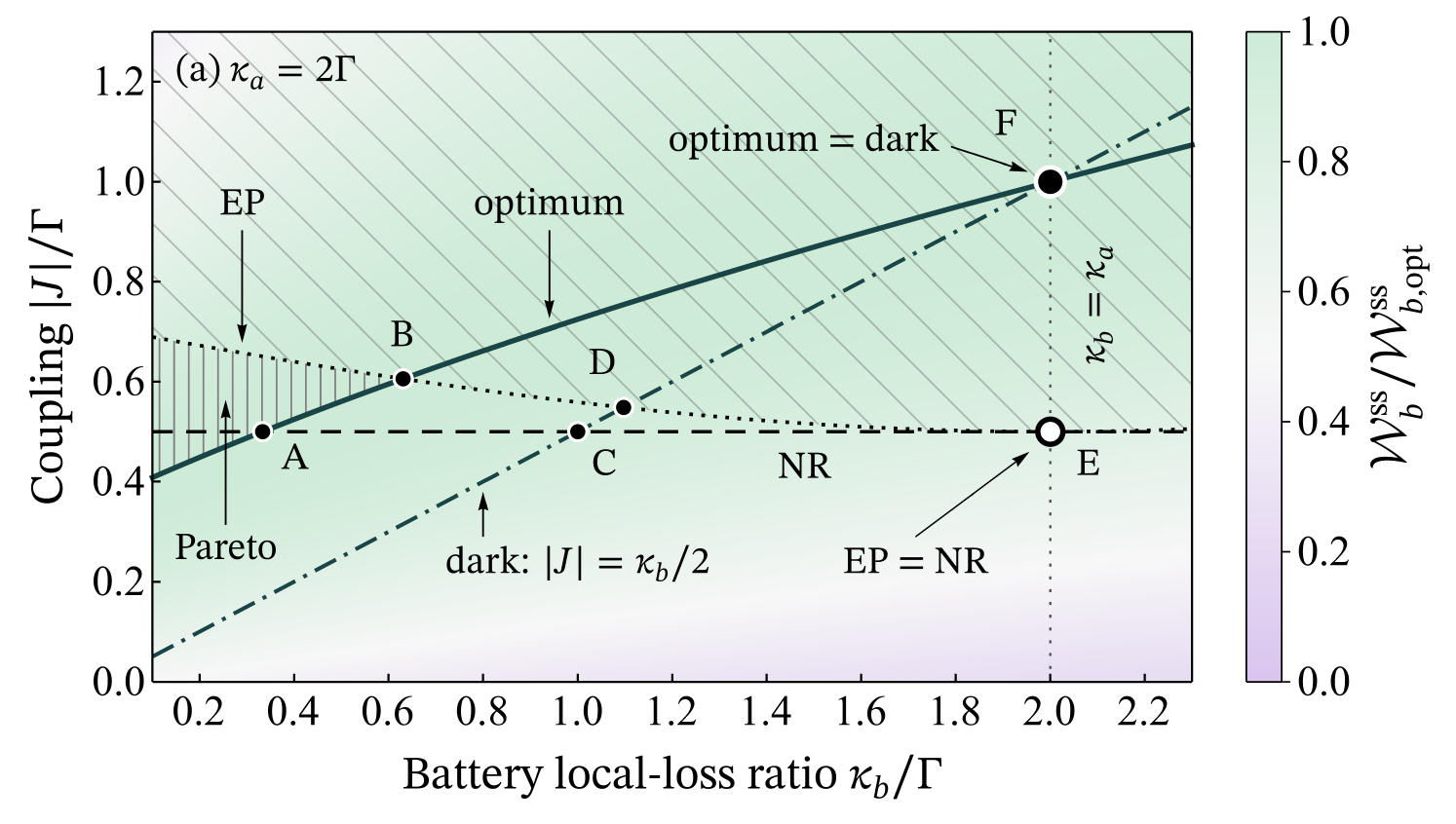}\hfill
\includegraphics[width=0.49\textwidth]{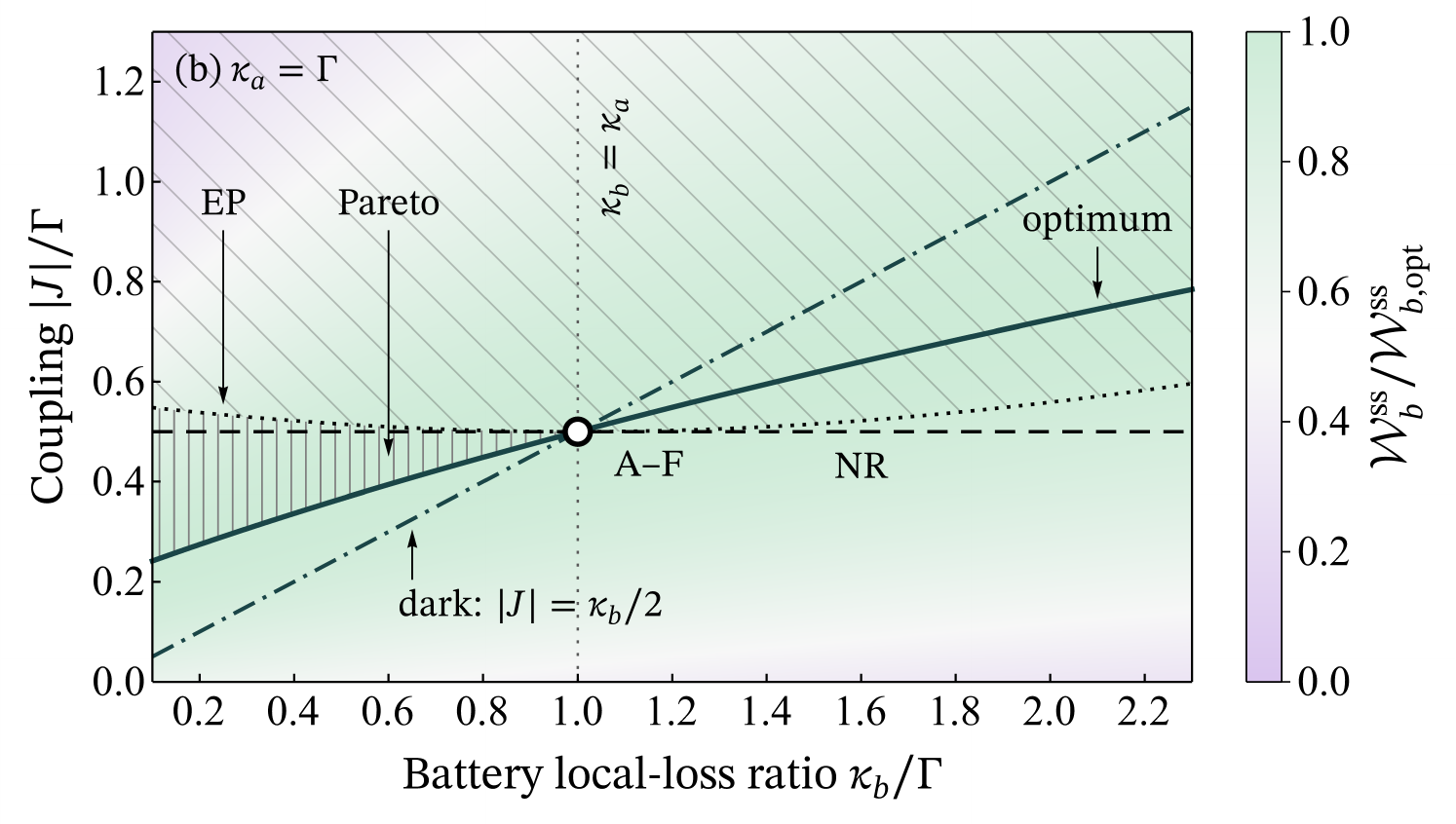}
\caption{\label{fig:unequal}Stationary ergotropy for unequal local losses as a function of the battery local-loss ratio $\kappa_b/\Gamma$ and the coupling $|J|/\Gamma$, at fixed charger loss (a) $\kappa_a=2\Gamma$ and (b) $\kappa_a=\Gamma$, resonant modes, and $J=i|J|$. The color shows the ergotropy normalized by its unrestricted maximum $\W_{b,\rm opt}^{\rm ss}$ at each $\kappa_b$. The vertically hatched region is the Pareto interval between the stationary optimum and the EP, which closes where the two cross. The diagonally hatched region above the EP has the largest spectral decay rate, $s=(\gamma_a+\gamma_b)/2$, which does not depend on $|J|$ [Eq.~\eqref{eq:unequal_decay}], as in Fig.~\ref{fig:heat}. In (a), on the vertical line $\kappa_b=\kappa_a$, the stationary optimum coincides with the dark point (filled circle, F) and the EP with perfect nonreciprocity (open circle, E), as in Fig.~\ref{fig:heat} at $\kappa/\Gamma=2$. Points A--F are listed in Table~\ref{tab:charging_points}. In (b), all six points merge at $\kappa_b=\Gamma$ and $|J|=\Gamma/2$ (open circle).}
\end{figure*}

\begin{table}[t]
\caption{Points A--F of Fig.~\figpanel{fig:unequal}{a}, where two of the couplings of Table~\ref{tab:unequal} coincide, for $\kappa_a=2\Gamma$, resonant modes, and $J=i|J|$.}
\label{tab:charging_points}
\begin{ruledtabular}
\begin{tabular}{c l c c}
Point & Condition & $|J|/\Gamma$ & $\kappa_b/\Gamma$ \\
\hline
A & $|J_{\rm opt}|=|J_{\rm NR}|$   & 0.50 & 0.33 \\
B & $|J_{\rm opt}|=|J_{\rm EP}|$   & 0.61 & 0.63 \\
C & $|J_{\rm dark}|=|J_{\rm NR}|$  & 0.50 & 1.00 \\
D & $|J_{\rm dark}|=|J_{\rm EP}|$  & 0.55 & 1.10 \\
E & $|J_{\rm EP}|=|J_{\rm NR}|$    & 0.50 & 2.00 \\
F & $|J_{\rm opt}|=|J_{\rm dark}|$ & 1.00 & 2.00 \\
\end{tabular}
\end{ruledtabular}
\end{table}

\subsection{Unequal local losses}
\label{sec:unequal}
With equal local losses, two pairs of operating conditions coincide. Perfect nonreciprocity and the EP both occur at $|J|=r$, and the dark point is also the stationary optimum, $|J|=\kappa/2$. Unequal losses generally separate all four. Keeping resonant modes and $J=i|J|$, the drift matrix of Eq.~\eqref{eq:mean} has eigenvalues
\begin{equation}
\lambda_\pm=-\frac{\gamma_a+\gamma_b}{2}\pm\sqrt{\frac{(\gamma_a-\gamma_b)^2}{4}+r^2-|J|^2},
\label{eq:unequal_eigen}
\end{equation}
and the four couplings are
\begin{equation}
\begin{aligned}
|J_{\rm NR}|&=r, & |J_{\rm dark}|&=\frac{\kappa_b}{2},\\
|J_{\rm opt}|&=\sqrt{\gamma_a\gamma_b}-r, & |J_{\rm EP}|^2&=r^2+\frac{(\kappa_a-\kappa_b)^2}{16}.
\end{aligned}
\label{eq:unequal_points}
\end{equation}
At $|J_{\rm NR}|$ the backward coupling $r+iJ=r-|J|$ vanishes, so the battery no longer acts on the charger, independently of the losses. The battery equation gives $\beta_{\ssub}=-(r+|J|)\alpha_{\ssub}/\gamma_b$, so the two fields become equal and opposite when $r+|J|=\gamma_b$. At this coupling, $|J_{\rm dark}|$, the collective field $\alpha_{\ssub}+\beta_{\ssub}$ vanishes and the common reservoir is not excited. The stationary optimum $|J_{\rm opt}|$ is the coupling that maximizes the stationary ergotropy, Eq.~\eqref{eq:unequalopt}. There $\beta_{\ssub}=-\sqrt{\gamma_a/\gamma_b}\,\alpha_{\ssub}$, so the fields are opposite but unequal, and the optimum is no longer dark. The EP is where the square root in Eq.~\eqref{eq:unequal_eigen} vanishes. It lies above $|J_{\rm NR}|$, and its collective field is generally nonzero.

The trade-off of Sec.~\ref{sec:tradeoff} survives, but its endpoints change. The spectral decay rate
\begin{equation}
s(|J|)=\begin{cases}
\dfrac{\gamma_a+\gamma_b}{2}-\sqrt{|J_{\rm EP}|^2-|J|^2}, & |J|<|J_{\rm EP}|,\\[3mm]
\dfrac{\gamma_a+\gamma_b}{2}, & |J|\ge|J_{\rm EP}|.
\end{cases}
\label{eq:unequal_decay}
\end{equation}
grows up to the EP and then stays at its largest value $(\gamma_a+\gamma_b)/2$. On the resonant branch, Eq.~\eqref{eq:Wss_polar} gives $\W_b^{\ssub}=\omega_b|\Es|^2(r+|J|)^2/(\Delta+|J|^2)^2$, which grows up to $|J_{\rm opt}|$ and falls beyond it. Maximizing it on the branch of largest spectral decay rate, $|J|\ge|J_{\rm EP}|$, gives
\begin{equation}
|J_{\rm opt}^{(s_{\max})}|=\max\bigl(|J_{\rm opt}|,|J_{\rm EP}|\bigr),
\label{eq:unequal_fixed}
\end{equation}
which reduces to Eq.~\eqref{eq:fixed} for equal losses. When $|J_{\rm opt}|<|J_{\rm EP}|$, the EP is optimal among the equally decaying couplings, and storage and decay compete on $|J_{\rm opt}|\le|J|\le|J_{\rm EP}|$, the counterpart of Eq.~\eqref{eq:spectralpareto}. When $|J_{\rm opt}|\ge|J_{\rm EP}|$, the stationary optimum maximizes both quantities. In either case the trade-off is bounded by the stationary optimum and the EP, not by perfect nonreciprocity or the dark point. For unequal local losses, perfect nonreciprocity never maximizes the spectral decay rate, but it can lie inside the Pareto interval or coincide with its lower endpoint when it maximizes stationary ergotropy (Appendix~\ref{app:unequal_NR}). Table~\ref{tab:unequal} compares the equal and unequal cases.
\begin{table}[tb]
\caption{\label{tab:unequal}Characteristic couplings on the resonant branch $J=i|J|$ for equal and unequal local losses. The Pareto interval exists for $\kappa<\Gamma$ and for $|J_{\rm opt}|<|J_{\rm EP}|$, respectively.}
\begin{ruledtabular}
\begin{tabular}{lcc}
 & $\kappa_a=\kappa_b=\kappa$ & $\kappa_a\neq\kappa_b$\\
\hline
$|J_{\rm NR}|$ & $r$ & $r$\\
$|J_{\rm EP}|$ & $r$ & $\sqrt{r^2+(\kappa_a-\kappa_b)^2/16}$\\
$|J_{\rm dark}|$ & $\kappa/2$ & $\kappa_b/2$\\
$|J_{\rm opt}|$ & $\kappa/2$ & $\sqrt{\gamma_a\gamma_b}-r$\\
$s_{\max}$ & $\gamma$ & $(\gamma_a+\gamma_b)/2$\\
$|J_{\rm opt}^{(s_{\max})}|$ & $\max(\kappa,\Gamma)/2$ & $\max(|J_{\rm opt}|,|J_{\rm EP}|)$\\
Pareto interval & $[\kappa/2,\,\Gamma/2]$ & $[\,|J_{\rm opt}|,|J_{\rm EP}|\,]$\\
\end{tabular}
\end{ruledtabular}
\end{table}

Figure~\figpanel{fig:unequal}{a} shows these couplings for $\kappa_a=2\Gamma$. Away from the equal-loss line $\kappa_b=\kappa_a$, all four couplings generally differ. For $\kappa_b<0.63\Gamma$ (left of point B) the stationary optimum lies below the EP, so the decay constraint selects the EP and the vertically hatched Pareto interval opens between them. For larger  $\kappa_b$ within the plotted range, the optimum lies above the EP and maximizes both storage and spectral decay rate. On the line $\kappa_b=\kappa_a$ the curves meet in pairs (points E and F) and recover the equal-loss result of Fig.~\ref{fig:heat}. In the plotted range, the four curves cross at six points, marked A--F in Fig.~\figpanel{fig:unequal}{a} and listed in Table~\ref{tab:charging_points}. Since $|J_{\rm EP}|\ge|J_{\rm NR}|$, with equality only for $\kappa_b=\kappa_a$, the EP and perfect nonreciprocity meet only at point E. For $\kappa_a=\Gamma$, all six points merge at $\kappa_b=\Gamma$ and $|J|=\Gamma/2$ [Fig.~\figpanel{fig:unequal}{b}]. There a single coupling is simultaneously the stationary optimum, the dark point, the EP, and the point of perfect nonreciprocity, as at $\kappa=\Gamma$ in Fig.~\ref{fig:heat}. 
\begin{figure*}[t]
\centering
\includegraphics[width=0.75\textwidth]{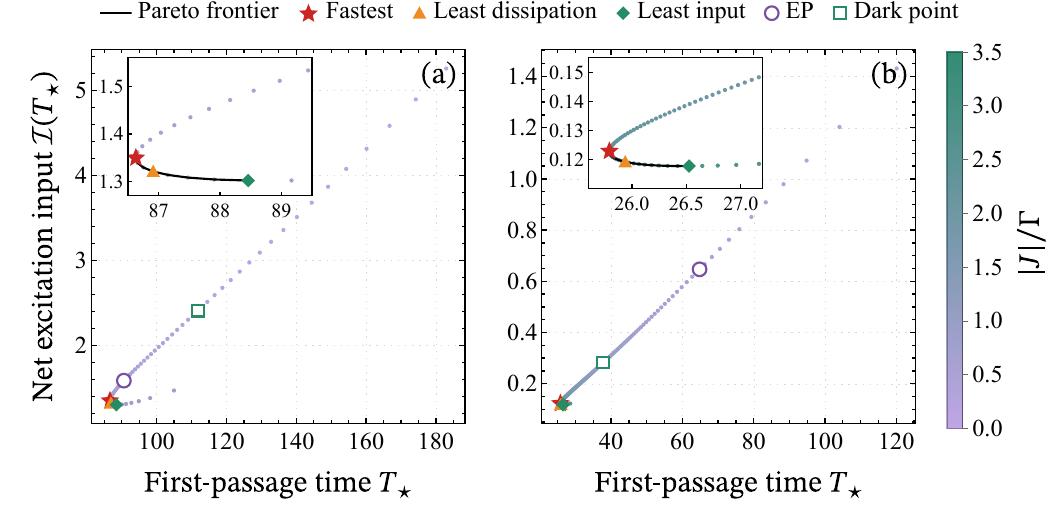}
\caption{\label{fig:pareto}Net excitation input $\I(T_\star)$ versus the first time $T_\star$ at which the battery reaches the target ergotropy $\W_\star$. The drive is constant, with $|\Es|=0.02$, $\Gamma=0.04$, and $\omega_L=\omega_b=1$. We give rates and ergotropies in units of $\omega_b$ and times in units of $1/\omega_b$.
(a) Weak local loss, $\kappa=0.02$ and $\W_\star=0.45$.
(b) Strong local loss, $\kappa=0.08$ and $\W_\star=0.04$.
Each dot represents a coupling on a uniform grid in $|J|\in[0.001,0.14]$ for which the target is reachable. Color gives $|J|/\Gamma$. Open circles and squares mark the EP and the stationary dark point, respectively. In each inset the star marks the shortest time, the orange triangle the minimum dissipation, and the diamond the least net input. Dissipation counts the total excitation lost to all three reservoirs up to $T_\star$. We locate all three minima numerically by varying $|J|$ continuously. The black curve traces the trade-off between time and input from the star to the diamond. We impose no spectral-decay constraint..
}
\end{figure*}

\section{Finite-time charging with a constant drive}
\label{sec:constant_drive}
How soon does the battery reach a prescribed ergotropy, and how much excitation must the drive supply by then? We return to equal local losses $\kappa_a=\kappa_b=\kappa$, resonance, and $J=i|J|$. We keep the coherent drive constant and vary only the coupling strength $|J|$, without imposing a spectral-decay constraint. Starting from the joint vacuum, Eq.~\eqref{eq:cancel} gives
\begin{align}
\alpha(t)&=-\frac{i \Es^*\gamma}{\gamma^2+\Omega^2}\left[1-e^{-\gamma t}\left(\cos\Omega t-\frac{\Omega}{\gamma}\sin\Omega t\right)\right],\nonumber\\
\beta(t)&=\frac{i \Es^*(|J|+r)}{\gamma^2+\Omega^2}\left[1-e^{-\gamma t}\left(\cos\Omega t+\frac{\gamma}{\Omega}\sin\Omega t\right)\right],
\label{eq:constant_solution}\\
\Omega^2&=|J|^2-r^2.\nonumber
\end{align}
Below the EP, $\Omega=i\sqrt{r^2-|J|^2}$ and the trigonometric functions become hyperbolic. At the EP, the square brackets reduce to $1-e^{-\gamma t}$ and $1-e^{-\gamma t}(1+\gamma t)$, respectively. 
At short times,
\[
\alpha(t)=-i\Es^*t+O(t^2),\quad
\beta(t)=\frac{i\Es^*(|J|+r)\,t^2}{2}+O(t^3).
\]
The drive first excites the charger, which then transfers excitation to the battery. Increasing $|J|$ speeds up this initial transfer, even when it lowers the stationary ergotropy.

The battery remains coherent, so $\W_b(t)=\omega_b|\beta(t)|^2$. For a target $\W_\star>0$, the first-passage time is
\begin{equation}
T_\star(|J|)=\inf\{t\ge0:\W_b(t;|J|)\ge\W_\star\}.
\label{eq:firstpass}
\end{equation}
We include only couplings that reach the target in finite time. For $|J|\le r$, the battery amplitude grows monotonically. For $|J|>r$, the first maximum, at $t=\pi/\Omega$, is the largest. It is therefore sufficient to follow the first rise, even when the target exceeds the stationary ergotropy.

Let $\I(T;|J|)$ be the net input from Eq.~\eqref{eq:input} up to time $T$, and let $\D_{\rm loss}(T;|J|)$ be the total excitation lost to the three reservoirs by that time. For the coherent states of this protocol, excitation conservation, derived in Sec.~\ref{sec:sharp_A} as Eq.~\eqref{eq:balance}, reads
\begin{equation}
\I(T;|J|)=|\beta(T;|J|)|^2+|\alpha(T;|J|)|^2+\D_{\rm loss}(T;|J|).
\label{eq:constant_balance}
\end{equation}
At the first-passage time, the first term is fixed by the target, $|\beta(T_\star;|J|)|^2=\W_\star/\omega_b$. The input at that time, $\I_\star(|J|)=\I(T_\star;|J|)$, can therefore be reduced only by leaving less excitation in the charger, by reducing the losses, or by doing both.

The insets of Fig.~\ref{fig:pareto} show two branches meeting at the star. A vertical line just to its right selects two couplings that reach the same target at the same time. The stronger coupling transfers excitation faster at first. The transfer then slows enough for the weaker coupling to catch up precisely at $T_\star$. Numerically, throughout $0<t<T_\star$, the stronger coupling leaves more ergotropy in the battery and less excitation in the charger. On resonance the charger amplitude stays aligned with the driving force during this rise, so the input rate is $2|\Es||\alpha(t)|$. The stronger coupling therefore draws less from the drive at every instant and lies on the lower branch. At $T_\star=88$ in Fig.~\figpanel{fig:pareto}{a} and $T_\star=26.5$ in Fig.~\figpanel{fig:pareto}{b}, choosing this branch saves $10.86\%$ and $15.11\%$ of the input, respectively, compared with the upper branch.

Allowing a little more time than the fastest protocol requires already saves input. Since the time is at its minimum at the fastest coupling, a slightly stronger coupling increases it only to second order, whereas the input decreases to first order. Allowing $0.1\%$ more time reduces the input by $1.30\%$ in (a) and $1.43\%$ in (b). Along the numerical Pareto frontier, the black curve from the star to the diamond, a further reduction in input requires more time. The dissipation is smallest at the triangle, but the input is smallest at the diamond, which uses $3.56\%$ and $4.07\%$ less input than the fastest protocol. It dissipates more but leaves less excitation in the charger. Table~\ref{tab:constant_minima} lists the three couplings and their excitation balances.

Both panels show this ordering, with the fastest couplings above the EP. In Fig.~\figpanel{fig:pareto}{a} the target lies below the stationary ergotropy of the fastest coupling, $\W_b^{\ssub}=0.5896$, whereas in Fig.~\figpanel{fig:pareto}{b} it is reached only through a transient overshoot, since $\W_b^{\ssub}=0.0348$. In both examples the EP and the stationary dark point require more time and input than the fastest protocol.

The three minima in each panel apply to the specified target and constant drive. We next ask how small the input and dissipation can be when we allow arbitrary charger control and prescribe the target at a fixed time.
\section{Sharp finite-time input and dissipation bounds}
\label{sec:bounds}
\subsection{From excitation balance to a trajectory cost}
\label{sec:sharp_A}
The battery receives excitation only through its coupling to the charger.
Writing the forward coupling as $r+iJ^*=g\,e^{i\phi}$, with $g=|r+iJ^*|$,
and defining $n_a=\langle a^\dagger a\rangle$ and $c_{ba}=\langle b^\dagger a\rangle$, the battery occupation obeys
\begin{equation}
\dot n_b=-2\gamma_b n_b-2g\operatorname{Re}\bigl(e^{i\phi}c_{ba}\bigr).
\label{eq:numberb}
\end{equation}
The second term is the excitation transfer to the battery, including the interference between coherent and collective coupling. 
For $g=0$ it vanishes, and Eq.~\eqref{eq:numberb} reduces to $\dot n_b=-2\gamma_b n_b$, so a battery starting from $n_b(0)=0$ stays empty at all times. We therefore take $g>0$.
We write $n_b=B^2$ with $B\ge0$, where $B$ is in general not the magnitude of $\beta$. Only $\operatorname{Re}(e^{i\phi}c_{ba})$ enters Eq.~\eqref{eq:numberb}, and the Cauchy--Schwarz inequality $|c_{ba}|^2\le n_an_b$ gives $|c_{ba}|/B\le\sqrt{n_a}$. For $B>0$, we therefore define the real quantities $X$ and $Y$ through the rotated and normalized correlation
\begin{equation}
X+iY=-e^{i\phi}\frac{c_{ba}}{B}.
\label{eq:xy}
\end{equation}
Equation~\eqref{eq:numberb} then reads $\dot n_b=-2\gamma_bn_b+2gBX$. At fixed $B$, the transfer term is determined by $X$ alone. The imaginary part $Y$ does not enter the battery number equation explicitly, but it can affect the collective loss through $\operatorname{Re}c_{ba}$ and, for coherent states, the phase dynamics discussed below.
Dividing this equation by $2B$ and using the Cauchy--Schwarz inequality, we obtain
\begin{equation}
\begin{aligned}
\dot B&=gX-\gamma_b B,\quad n_a\ge X^2+Y^2,\\
\operatorname{Re}c_{ba}&=-B(X\cos\phi+Y\sin\phi).
\end{aligned}
\label{eq:constraints}
\end{equation}
For product coherent states with $B>0$, $c_{ba}=\beta^*\alpha$ and the inequality becomes an equality. With $\beta=Be^{i\theta}$, Eq.~\eqref{eq:xy} gives $\alpha=-(X+iY)e^{i(\theta-\phi)}$, so $X+iY$ fixes the charger amplitude up to a known phase factor, and $|\alpha|=\sqrt{X^2+Y^2}$. At a given $B>0$, prescribing the net occupation growth $\dot n_b=2B\dot B$ fixes $X=(\dot B+\gamma_bB)/g$, and Eq.~\eqref{eq:constraints} then requires $n_a\ge(\dot B+\gamma_bB)^2/g^2$. This is a necessary lower bound on the charger occupation for a given battery growth rate, not an assumption that every such trajectory is attainable, and it holds without assuming a coherent or Gaussian state.

The function $B=\sqrt{n_b}$ is Lipschitz continuous and therefore absolutely continuous and differentiable almost everywhere.\footnote{From Eq.~\eqref{eq:numberb} and Cauchy--Schwarz, $|d\sqrt{n_b+\varepsilon}/dt|\le\gamma_b\sqrt{n_b}+g\sqrt{n_a}$ almost everywhere for every $\varepsilon>0$. The right-hand side is bounded on $[0,T]$ by continuity of the occupations, so the regularized functions have a common Lipschitz constant, and their uniform limit $B$ has the same constant since $0\le\sqrt{n_b+\varepsilon}-\sqrt{n_b}\le\sqrt{\varepsilon}$. Lipschitz continuity implies absolute continuity, and the latter implies differentiability almost everywhere and the integral representation by the derivative; see Ref.~\cite{Folland1999}, Chap.~3, Sec.~3.5, Theorem~3.35, p.~106.} On the set where $B=0$, we take $X=Y=0$. Then $c_{ba}=0$ by Cauchy–Schwarz, and $\dot B=0$ almost everywhere on this set, since $B\ge0$ and its derivative vanishes at any differentiable interior minimum. Hence Eq.~\eqref{eq:constraints} holds almost everywhere on $[0,T]$.

The total excitation number $N=a^\dagger a+b^\dagger b$ commutes with the coupling $J$ and the battery detuning. Its rate of change is therefore the input from $H_a(t)$ minus the total loss rate $\mathcal L$,
\begin{equation}
\begin{aligned}
\frac{d\langle N\rangle}{dt}&=i\langle[H_a,a^\dagger a]\rangle-\mathcal L,\\
\mathcal L&=\kappa_a n_a+\kappa_b n_b
+\Gamma\langle(a+b)^\dagger(a+b)\rangle\\
&=2\gamma_a n_a+2\gamma_b B^2+4r\operatorname{Re}c_{ba}.
\end{aligned}
\label{eq:loss}
\end{equation}
Interference changes the collective loss, but each channel has a nonnegative flux, so $\mathcal L\ge0$. Integrating from $0$ to $T$ with vacuum initial conditions for the charger and battery yields 
\begin{equation}
\I(T)=n_a(T)+B(T)^2+\int_0^T\mathcal L\,dt.
\label{eq:balance}
\end{equation}
Here $\I(T)$ is the net excitation input of Eq.~\eqref{eq:input}, and Eq.~\eqref{eq:balance} accounts for the final occupations and the total dissipated excitation $\D_{\rm loss}(T)=\int_0^T\mathcal L\,dt$. To bound these two costs for a prescribed final battery occupation, define
\begin{equation}
\begin{aligned}
c&=\frac{2\gamma_a}{g^2},\quad q=\gamma_b-\frac{rg\cos\phi}{\gamma_a},\quad
Y_*=\frac{r\sin\phi}{\gamma_a}B.
\end{aligned}
\label{eq:cq}
\end{equation}
Using Eq.~\eqref{eq:constraints}, we complete the squares in the loss rate to obtain
\begin{equation}
\begin{aligned}
\mathcal L={}&2\gamma_a(n_a-X^2-Y^2)+2\gamma_a(Y-Y_*)^2\\
&+c(\dot B+qB)^2+\frac{2\Delta}{\gamma_a}B^2.
\end{aligned}
\label{eq:loss_squares}
\end{equation}
The first two terms are nonnegative. The first is zero when the normalized correlation saturates Cauchy--Schwarz, $n_a=X^2+Y^2$. The second is zero when $Y=Y_*$, the value minimizing the loss at fixed $B$ and $\dot B$. Dropping these two terms gives a lower bound on $\D_{\rm loss}(T)$ for any admissible quantum evolution. By Eq.~\eqref{eq:balance}, it also gives a lower bound on the net excitation input $\I(T)$ at fixed final battery occupation, since $n_a(T)\ge0$. At this stage we do not assume that the first two terms can be set to zero for an arbitrary trajectory satisfying the full dynamics. We first minimize the lower-bound functional over $B(t)$ with fixed endpoint values. We then prove that its minimum is approachable by coherent control in Sec.~\ref{sec:coh_sharp} and Appendix~\ref{app:patch}.

\subsection{Optimal trajectory and ergotropy bounds}
We now minimize the integral of the last two terms of Eq.~\eqref{eq:loss_squares} over nonnegative, absolutely continuous trajectories with square-integrable derivative. We fix $B(0)=\sqrt{n_b(0)}=0$ and $B(T)=B_f\ge0$, the final value of $\sqrt{n_b}$, which corresponds to the battery energy $\omega_bB_f^2$. Expanding the square, the cross term integrates to the boundary term $cqB_f^2$, leaving the functional $c\int_0^T(\dot B^2+\nu^2B^2)dt$ with
\begin{equation}
\nu^2=q^2+\frac{\Delta g^2}{\gamma_a^2}>0.
\label{eq:nu}
\end{equation}
In terms of the original parameters, using $g\cos\phi=r+|J|\sin\theta_J$ and $g\sin\phi=|J|\cos\theta_J$ with $J=|J|e^{i\theta_J}$, this becomes
\begin{equation}
\nu^2=\frac{\gamma_b}{\gamma_a}\bigl(|J|^2+\Delta\bigr)-\frac{r^2|J|^2\cos^2\theta_J}{\gamma_a^2},
\label{eq:nu_phys}
\end{equation}
which is positive because $\cos^2\theta_J\le1$ and $\Delta>0$.
For $f(B,\dot B)=c(\dot B^2+\nu^2B^2)$, the fixed-endpoint Euler--Lagrange equation $d(\partial f/\partial\dot B)/dt=\partial f/\partial B$ gives $\ddot B=\nu^2B$~\cite{GelfandFomin}. 
With the above boundary conditions, its solution is
\begin{equation}
B_*(t)=B_f\frac{\sinh(\nu t)}{\sinh(\nu T)}.
\label{eq:trajectory}
\end{equation}
A subscript $*$ marks optimal quantities, such as $Y_*$ and $B_*$, a superscript $*$ denotes complex conjugation, and $\star$ marks the target ergotropy $\W_\star$ and the quantities at the time $T_\star$ when it is first reached (Sec.~\ref{sec:constant_drive}). Appendix~\ref{app:variational_gap} proves that $B_*$ is the unique global minimizer of the functional, not only a stationary solution. It grows fastest near the deadline, which shortens the time excitation spends in the lossy battery. On $B_*$, the last two terms of Eq.~\eqref{eq:loss_squares} integrate to their minimum value $c[q+\nu\coth(\nu T)]B_f^2$. With the dimensionless input factor
\begin{equation}
Q(T,J)=1+c[q+\nu\coth(\nu T)],
\label{eq:Q}
\end{equation}
the excess net excitation input of any admissible protocol decomposes exactly as
\begin{align}
&\I(T)-Q(T,J)\,n_b(T)
\label{eq:gap}\\
&=2\gamma_a\int_0^T(n_a-X^2-Y^2)\,dt+2\gamma_a\int_0^T(Y-Y_*)^2\,dt
\nonumber\\
&+c\int_0^T(\dot B-\dot B_*)^2\,dt+c\nu^2\int_0^T(B-B_*)^2\,dt+n_a(T).
\nonumber
\end{align}

Here $B_*$ is evaluated with $B_f=B(T)$, so $B-B_*$ vanishes at both endpoints. The mixed terms from expanding the functional cancel after integration by parts because $\ddot B_*=\nu^2B_*$ (Appendix~\ref{app:variational_gap}). The first term on the right-hand side is the residual charger excitation, the next two are nonnegative correlation penalties, and the last two measure the departure from the optimal trajectory.
Since $\W_b(T)\le\omega_b n_b(T)$, Eq.~\eqref{eq:gap} gives our main finite-time bound,
\begin{equation}
\W_b(T)\le\frac{\omega_b\I(T)}{Q(T,J)}.
\label{eq:mainbound}
\end{equation}
Remarkably, the factor $Q^{-1}$ above 
can be interpreted as {\it the maximal percentage} of the net input energy that, after a time $T$ has elapsed, is converted into the target ergotropy.
For positive losses and finite nonzero forward coupling, $\nu>|q|$ and $Q>1$. Hence only a fraction of the net input can remain as ergotropy, and the rest remains in the charger and battery or is dissipated. The gap $\I-Q\W_b/\omega_b$ includes the terms in Eq.~\eqref{eq:gap} and the additional penalty $Q(n_b-\W_b/\omega_b)$ for nonextractable energy.

Equation~\eqref{eq:gap} also gives $\I(T)-Q(T,J)n_b(T)\ge n_a(T)$. Subtracting the final occupations of both modes and using Eq.~\eqref{eq:balance}, we find
\begin{equation}
\begin{aligned}
\D_{\rm loss}(T)&\ge [Q(T,J)-1]n_b(T)\\
&\ge [Q(T,J)-1]\frac{\W_b(T)}{\omega_b}.
\end{aligned}
\label{eq:dissbound}
\end{equation}
This bound does not require the charger to be empty at the deadline. It quantifies the unavoidable excitation loss through all three reservoirs, rather than the full thermodynamic heat of the controlled interacting system. Both Eqs.~\eqref{eq:mainbound} and~\eqref{eq:dissbound} make no Gaussian assumption and hold for arbitrary Hamiltonian charger control.

\subsection{Approaching the bounds with coherent pulses}
\label{sec:coh_sharp}
The minimization gives a lower bound, which is sharp only if a protocol satisfying all equations of motion and starting from vacuum can approach it. We construct such protocols using only coherent control of the charger. For the resulting product coherent states, $\W_b=\omega_bB^2$ and $n_a=X^2+Y^2$.

Writing $\beta=Be^{i\theta}$, the battery equation in Eq.~\eqref{eq:mean} is equivalent, for $B>0$, to
\begin{equation}
\begin{aligned}
\alpha&=-(X+iY)e^{i(\theta-\phi)},\\
X&=\frac{\dot B+\gamma_bB}{g},\quad
\dot\theta=-\delta_b+\frac{gY}{B}.
\end{aligned}
\label{eq:construct}
\end{equation}
The remaining loss penalty vanishes for $Y=Y_*$. Since $Y_*/B$ is constant, the phase of the minimizing trajectory is $\theta_*(t)=\theta_0+\omega_* t$ with $\omega_*=-\delta_b+rg\sin\phi/\gamma_a$. For $J=i|J|$ on resonance, this phase is constant. The charger amplitude follows from the battery equation and the coherent drive from the charger equation. Appendix~\ref{app:patch} gives both amplitudes and the pulse, including their time dependence for the Euler--Lagrange solution $B_*$.

The minimizer $B_*$ itself cannot be realized from the joint vacuum by a regular drive, because $\dot B_*(0)>0$ for $B_f>0$, whereas $\alpha(0)=\beta(0)=0$ requires $\dot B(0^+)=0$. An empty charger at the final time also requires $\dot B(T)=-\gamma_bB_f$ and $Y(T)=0$. We therefore construct an explicit smooth sequence of complex battery amplitudes with these endpoint conditions (Appendix~\ref{app:patch}), for which the two mean-amplitude equations fix the charger amplitude and the drive. The independently derived correlation equation and the normally ordered covariance dynamics show that each member is an exact solution of the full master equation. Vacuum loss produces no excitations beyond the coherent amplitudes in this passive, coherently driven system.

The excess integrated loss of the sequence vanishes as its endpoint corrections become more localized. With $B_f^2=\W_\star/\omega_b$ and an empty charger at $T$, the net input tends to $Q\W_\star/\omega_b$ and the dissipated excitation to $(Q-1)\W_\star/\omega_b$ along the same sequence. Both bounds are therefore sharp as infima for unrestricted Hamiltonian charger control, and coherent pulses suffice to approach them. The required drive peaks grow without bound in this limit, and excitation returned to the source is credited in the net input. We impose a terminal target, not a first-passage condition, and do not claim sharpness for a finite drive amplitude.

\subsection{Cost of fast charging}
For a fixed target $\W_\star>0$ at time $T$, let $\I_{\min}(T,J)$ and $\D_{\rm loss,min}(T,J)$ be the infima of the net excitation input and the total dissipated excitation over unrestricted charger controls that start from vacuum and satisfy $\W_b(T)\ge\W_\star$. Equations~\eqref{eq:mainbound} and~\eqref{eq:dissbound}, together with the coherent construction, give
\begin{equation}
\begin{aligned}
\I_{\min}(T,J)&=Q(T,J)\frac{\W_\star}{\omega_b},\\
\D_{\rm loss,min}(T,J)&=[Q(T,J)-1]\frac{\W_\star}{\omega_b}.
\end{aligned}
\label{eq:joint_infima}
\end{equation}
Equation~\eqref{eq:joint_infima} is our main result. Written as the maximum useful excitation fraction, it reads
\begin{equation}
\begin{aligned}
&\frac{\W_\star}{\omega_b\,\I_{\min}(T,J)}=\frac{1}{Q(T,J)},\\
&Q(T,J)=1+2\,\frac{\Delta-r|J|\sin\theta_J+\gamma_a\nu\coth(\nu T)}{r^2+|J|^2+2r|J|\sin\theta_J},
\end{aligned}
\label{eq:main_result}
\end{equation}
with $\nu$ given by Eq.~\eqref{eq:nu_phys}. Through Eq.~\eqref{eq:defs}, the right-hand side depends only on $\kappa_a$, $\kappa_b$, $\Gamma$, $J=|J|e^{i\theta_J}$, and $T$. The second term of $Q$ is strictly positive,\footnote{The denominator equals $g^2=|r+iJ^*|^2>0$. Multiplying Eq.~\eqref{eq:nu} by $\gamma_a^2$ and using $\gamma_aq=\Delta-r|J|\sin\theta_J$ gives $\gamma_a^2\nu^2=(\Delta-r|J|\sin\theta_J)^2+\Delta g^2$, so $\gamma_a\nu>|\Delta-r|J|\sin\theta_J|$. Since $\coth(\nu T)>1$, the numerator exceeds $\Delta-r|J|\sin\theta_J+|\Delta-r|J|\sin\theta_J|\ge0$.} so $0<\W_\star/(\omega_b\I_{\min})<1$.

The two infima  in Eq.~\eqref{eq:joint_infima} differ only by the stored excitation $\W_\star/\omega_b$ and hence select the same optimal static coupling. At fixed loss rates and static coupling with $g>0$, both decrease strictly with $T$ because $\coth(\nu T)$ does. Since $\nu\coth(\nu T)=T^{-1}+O(T)$,
we have $TQ(T,J)\to2\gamma_a/g^2$ as $T\to0^+$, and
\begin{equation}
\begin{aligned}
\lim_{T\to0^+} T\I_{\min}(T,J)
&=\lim_{T\to0^+} T\D_{\rm loss,min}(T,J)\\
&=\frac{2\gamma_a}{g^2}\frac{\W_\star}{\omega_b}\\
&=\frac{2\gamma_a}{r^2+|J|^2+2r|J|\sin\theta_J}\frac{\W_\star}{\omega_b}.
\end{aligned}
\label{eq:short_time_tradeoff}
\end{equation}
Reaching a fixed nonzero ergotropy in an arbitrarily short time therefore requires the drive to supply a diverging number of excitations, almost all of which are dissipated, even without a bound on the drive amplitude.
Rapid transfer through the finite forward coupling requires a large charger occupation, and this occupation incurs loss. Unlike the trade-off between stationary storage and spectral decay, this restriction holds for all positive local-loss rates, including unequal ones. It is a resource-dependent charging-time bound, not an energy--time uncertainty relation, since the ergotropy is extractable work, not an energy uncertainty.
\begin{figure}[tbp]
\centering
\includegraphics[width=1\linewidth]{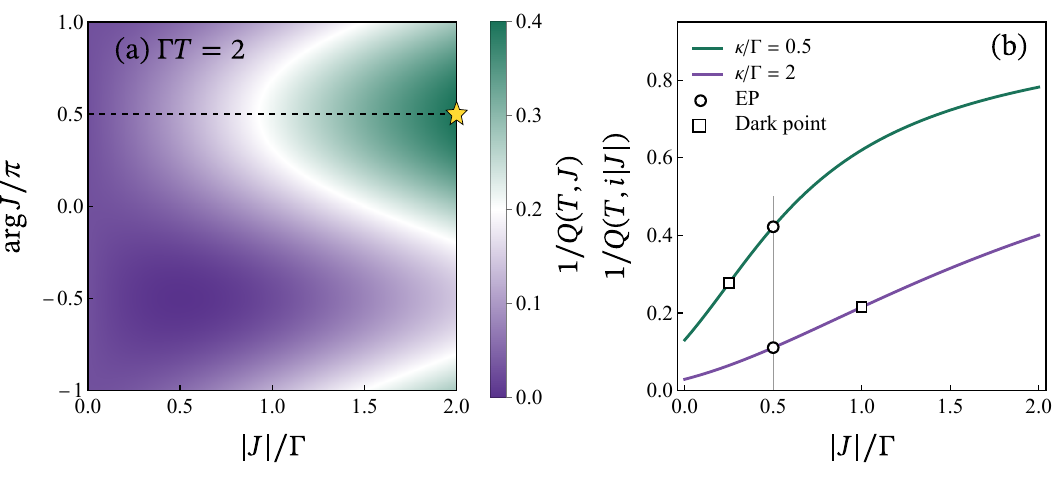}
\caption{\label{fig:bound}Maximum useful excitation fraction $1/Q(T,J)$ in the unrestricted coherent-pulse limit, at $\Gamma T=2$. (a) Dependence on the coupling magnitude and phase for equal local losses $\kappa_a=\kappa_b=2\Gamma$. The dashed line marks the optimal phase, and the star marks the optimal coupling for the cap $J_{\max}=2\Gamma$. (b) Dependence on the coupling magnitude at that phase for $\kappa/\Gamma=0.5$ and $2$. Open circles and squares mark the EP and the stationary dark point, respectively, as in Fig.~\ref{fig:pareto}, and the vertical line marks the EP, $|J|=r$. The input is the net excitation input of Eq.~\eqref{eq:input}.}
\end{figure}
\subsection{Optimal static coupling for a fixed target and deadline}
The factor $Q(T,J)$ determines the best static coupling at a fixed target and deadline. We minimize it at fixed loss rates under the coupling cap $|J|\le J_{\max}$. Using $\nu^2-q^2=\Delta g^2/\gamma_a^2$, we split Eq.~\eqref{eq:Q} into a part that remains for long charging times and a part that vanishes for them,
\begin{equation}
Q(T,J)=1+\frac{2\Delta}{\gamma_a(\nu-q)}+
\frac{4\gamma_a}{g^2}\frac{\nu}{e^{2\nu T}-1}.
\label{eq:rewrite}
\end{equation}
The two positive terms give the cost due to finite coupling and loss, and the additional cost of a finite charging time $T$, respectively. 

To see which coupling phase is best, fix $|J|$ and vary $\theta_J$. Since $g^2=r^2+|J|^2+2r|J|\sin\theta_J$, $q=\gamma_b-r(r+|J|\sin\theta_J)/\gamma_a$, and $\nu$ is given by Eq.~\eqref{eq:nu_phys}, the choice $J=i|J|$, that is $\theta_J=\pi/2$, maximizes $g$ and $\nu$ and minimizes $q$.
It consequently minimizes both positive terms in Eq.~\eqref{eq:rewrite}, since $\nu-q>0$ and the function $\nu/(e^{2\nu T}-1)$ decreases with positive $\nu$.
Physically, at this phase the coherent part $iJ^*=|J|$ of the forward coupling adds in phase to its reservoir part $r$, so $g=r+|J|$ is largest and a given transfer rate needs less charger excitation.

At this phase the parameters become
\begin{eqnarray}
\begin{aligned}
g&=|J|+r,\quad q=\gamma_b-\frac{r(|J|+r)}{\gamma_a},\\
\nu&=\sqrt{\frac{\gamma_b}{\gamma_a}(|J|^2+\Delta)}.
\end{aligned}
\label{eq:optimalphase}
\end{eqnarray}

Increasing $|J|$ increases $g$, decreases $q$, and increases $\nu$ for $|J|>0$. It thus reduces the input factor $Q$. For a nonzero coupling budget and $\Gamma>0$, the optimal static coupling is
\begin{equation}
J=iJ_{\max}.
\label{eq:Jopt}
\end{equation}
%

With free pulse shaping, the strongest allowed coupling is therefore optimal, rather than the EP or the stationary dark point.

Figure~\figpanel{fig:bound}{a} shows the dependence of the sharp useful excitation fraction $1/Q$ on the magnitude and phase of $J$. For a given magnitude, the forward-enhancing phase lies on the dashed line. In the opposite direction, the coherent contribution can cancel the forward coupling, and the fraction vanishes when the initially empty battery is inaccessible. The star marks the maximum at the allowed coupling cap. Figure~\figpanel{fig:bound}{b} follows the optimal phase for two loss ratios. In each case the useful fraction increases monotonically with the coupling, and the larger local-loss rate gives a smaller useful fraction. Neither the stationary dark point nor the EP is a maximum of this curve unless it is itself the coupling cap. 

At long times, the last term of Eq.~\eqref{eq:rewrite} vanishes and 
we obtain 
\begin{align}
\lim_{T \rightarrow \infty}Q(T,J)&=1+\frac{2\gamma_a(\nu+q)}{g^2}
\label{eq:Q-limit}\\
&=1+\frac{2\bigl[\Delta-r|J|+\sqrt{\gamma_a\gamma_b(\Delta+|J|^2)}\,\bigr]}{(|J|+r)^2}
\nonumber
\end{align}
with $\Delta=\gamma_a \gamma_b - r^{2}$.
This is the smallest input per stored excitation needed to bring the battery to the target ergotropy once, at the end of a long charging interval. It does not include the input needed afterwards to hold the battery at that ergotropy, which grows with the holding time because the stored excitation keeps decaying.
Writing $\Delta$ and $r$ explicitly in terms of $\Gamma$ and the local dissipation rates shows that Eq.~\eqref{eq:Q-limit} tends to 1 when either $|J|$ or $\Gamma$ goes to infinity.
This means that 100\% of the input can be turned into battery ergotropy only in the limit of infinitely strong coupling between charger and battery, either coherent, through $J$, or dissipative, through the common reservoir $\Gamma$.
\section{Charging tasks and the meaning of optimality}
\label{sec:tasks}
We now compare how the optimal coupling depends on the charging task, i.e., on the figure of merit and on the quantities held fixed. We have considered the following main tasks (as summarized in Table~\ref{tab:rules}):

(1)~For the maximum stationary ergotropy at a constant drive amplitude and given loss rates, the optimal coupling on resonance is $J=i|J_{\rm opt}|$ with $|J_{\rm opt}|=\sqrt{\gamma_a\gamma_b}-\Gamma/2$ [Eq.~\eqref{eq:unequalopt}]. For equal local losses, $\kappa_a=\kappa_b=\kappa$, it reduces to $\kappa/2$, and the stationary state is dark to the common reservoir. This optimum agrees with the weak-drive result for qubit batteries~\cite{Sreekanth2026}, but here it is exact at any drive strength. For unequal local losses, the stationary optimum, collective darkness, perfect nonreciprocity, and the EP generally occur at four different couplings.
\begin{table*}[tbp]
\caption{\label{tab:rules}Main charging tasks and the optimal static coupling. Tasks 1 and 2 assume resonance and $J=i|J|$. The optimum of task 3 is an infimum.}
\begin{ruledtabular}
\begin{tabular}{cp{0.19\textwidth}p{0.2\textwidth}p{0.19\textwidth}cc}
 & & & & \multicolumn{2}{c}{Optimal $|J|$}\\
\cline{5-6}
No. & Charging task & Optimized quantity & Held fixed & Equal losses & Unequal losses\\
\hline
1 & \raggedright Stationary storage & \raggedright Largest stationary ergotropy & \raggedright Drive amplitude, loss rates & $\kappa/2$ & $\sqrt{\gamma_a\gamma_b}-r$\\
2 & \raggedright Storage at the largest spectral decay rate & \raggedright Largest stationary ergotropy for $|J|\ge|J_{\rm EP}|$ & \raggedright As in task 1 & $\max(\kappa,\Gamma)/2$ & $\max(|J_{\rm opt}|,|J_{\rm EP}|)$\\
3 & \raggedright Charging to a target ergotropy at a given time & \raggedright Smallest net input and dissipation & \raggedright Target $\W_\star$, time $T$, loss rates, $|J|\le J_{\max}$, free pulse shape & \multicolumn{2}{c}{$J=iJ_{\max}$}\\
\end{tabular}
\end{ruledtabular}
\end{table*}
(2)~The spectral decay rate $s$ is the decay rate of the slowest mode [Eqs.~\eqref{eq:decay} and~\eqref{eq:unequal_decay}]. On resonance with $J=i|J|$, it takes its largest value for all $|J|\ge|J_{\rm EP}|$. If the stationary ergotropy is maximized only among these couplings, the optimum becomes $|J|=\max(|J_{\rm opt}|,|J_{\rm EP}|)$ [Eq.~\eqref{eq:unequal_fixed}], i.e., $\max(\kappa,\Gamma)/2$ for equal losses. This is the only main task that can in itself select the EP, and it does so when $|J_{\rm opt}|\le|J_{\rm EP}|$, i.e., $\kappa\le\Gamma$ for equal losses. For $\kappa>\Gamma$, the optimum is instead the dark point, which stores more than the EP at the same spectral decay rate.

(3)~For charging to a target ergotropy $\W_\star$ at a given time $T$ with a freely shaped pulse and $|J|\le J_{\max}$, we derived sharp bounds on the net excitation input and the dissipated excitation [Eq.~\eqref{eq:joint_infima}]. These bounds hold for arbitrary Hamiltonian control of the charger. Both are lowest at the largest allowed coupling with the optimal phase, $J=iJ_{\max}$ [Eq.~\eqref{eq:Jopt}], and both grow inversely with $T$ at short times. These minima are infima: coherent pulses can approach them arbitrarily closely, but only with unbounded drive peaks.

For a constant drive and equal local losses, we have also optimized the coupling numerically for reaching $\W_\star$ for the first time (Sec.~\ref{sec:constant_drive}, Fig.~\ref{fig:pareto}, and Table~\ref{tab:constant_minima}). In both examples studied, the shortest charging time, the least dissipation, and the least net input require three different, successively larger couplings, all above the EP. The last two differ because excitation can remain in the charger, whereas the ideal pulse in task~(3) empties it.

The meaning of ``optimal'' therefore depends on the question asked: a global optimum for the stationary ergotropy, a constrained optimum if the largest spectral decay rate is also required, a Pareto optimum (in general, an interval of couplings) if storage is traded against the decay rate, and an infimum for pulsed charging. The EP, perfect nonreciprocity, and collective darkness are physical conditions, not optimality criteria. They are optimal only when they coincide with one of these optima.
\section{Experimental implementation}
\label{sec:experiment}
The model can be realized on the trapped-ion platform of Ref.~\cite{Zhang2026}. There, two motional modes of a single ion act as charger and battery, a radio-frequency field at their difference frequency provides the coherent coupling $J$ with a tunable phase, a laser-cooled internal transition engineers the shared reservoir, and a resonant radio-frequency force on the charger mode provides the drive $\Es$. Local losses are negligible in that experiment, and when both modes couple equally to the internal transition, as in its measurement at the EP, our model with $\kappa_a=\kappa_b=0$ describes it directly. At $|J|=r$, Eq.~\eqref{eq:stationary} then reproduces its ideal steady state, $|\beta_{\ssub}|=4|\Es|/\Gamma$. In this limit $\Delta\to0$ and the stationary bound of Eq.~\eqref{eq:global} grows without limit, as in reservoir-engineered superoptimal charging~\cite{Ahmadi2025}. Vanishing local loss is, however, only an approximation, and the stored energy is then limited by residual heating of the modes and by the practical limits of the trap.

The finite-time bound of Eq.~\eqref{eq:main_result} remains finite in this limit. For $J=i|J|$ it reduces to
\begin{equation}
Q(T,J)=1+\frac{4r|J|}{(r+|J|)^2\,(e^{2|J|T}-1)},
\end{equation}
and at perfect nonreciprocity, $|J|=r$, 
Eq.~\eqref{eq:mainbound} becomes
\begin{equation}
\frac{\W_b(T)}{\omega_b\,\I(T)}\le1-e^{-\Gamma T}.
\label{eq:benchmark}
\end{equation}
This parameter-free curve bounds the fraction of the net excitation input that can be stored by time $T$. Every charging protocol at $|J|=r$ lies below it, and only shaped pulses approach it.
Remarkably, in the limit of vanishing local dissipation, the shared reservoir ($r>0$) always helps in the stationary limit, leading to a larger ergotropy, since every coupling $|J|>0$ then lies in the strong regime of Appendix~\ref{app:reservoir}. For finite times, however, it always gives $Q>1$, while for $r=0$ one has $Q=1$, which means that all of the net input can be transferred to the battery.

For the parameters of Ref.~\cite{Zhang2026}, $\Gamma\approx2\pi\times0.47$\,kHz, so, at $|J|=r$, at most $63\%$ of the input can be stored after $1/\Gamma\approx0.34$\,ms, while for $T\gtrsim4$\,ms the bound approaches one. Both modes stay coherent for more than 6\,ms, so the heating and dephasing of the modes, which our model neglects, do not affect the charging on these time scales.

Adding weak, unequal, independent local losses, for example by sideband cooling of each mode through a second ion, separates the four operating conditions of Sec.~\ref{sec:unequal}, and scanning $|J|$ would then locate the stationary optimum and the EP as two different couplings.
\section{Summary and Discussion}
\label{sec:summary}
In this paper we have studied how the optimal coupling between a harmonic charger and battery depends on the charging task when both are coupled to local and common vacuum reservoirs. The answer is not a single special point. For equal local losses, the stationary ergotropy is largest for a state that is dark to the common reservoir, at any drive strength. The EP is preferred only when the largest spectral decay rate is required and the collective loss exceeds the local loss. Otherwise, the dark point outperforms it in both storage and decay. With unequal local losses, these special couplings generally separate.

With a constant drive, the fastest coupling to reach a target ergotropy lies above the EP in the examples studied, while a slightly stronger coupling needs less input. For an arbitrary drive pulse, we derived sharp bounds on the input and dissipation needed to reach the target by a given time. These bounds hold for any Hamiltonian control of the charger and are approached by explicit coherent pulses. In the short-time limit, both costs grow inversely with the charging time, and they are smallest at the largest forward coupling, which is generally neither the EP nor the dark point. In a trapped-ion setup with negligible local losses, this bound can be tested directly.

For vacuum reservoirs and a time-independent coupling, our results show that the EP is not a universally optimal operating point of a quantum battery. The best coupling is set by the charging task and by the balance between local and collective losses, and the bounds derived here provide benchmarks for other dissipatively coupled bosonic devices.

\begin{acknowledgments}
TA acknowledges partial support from the National Science Centre, Poland (Maestro-21 contract no. 2021/42/A/ST2/00356).
BA and PH acknowledge support from the IRA Programme (project no. FENG.02.01-IP.05-0006/23) financed by FENG program 2021-2027, Priority FENG.02, Measure FENG.02.01., with the support of the FNP. 
AM acknowledges support from the QEC4QEA project, funded by the
European High Performance Computing Joint Undertaking (EuroHPC JU,
Grant No. 101194322) and the Polish NCBR (Grant No.
DWM/EuroHPC/2023/429/2025).
\end{acknowledgments}

\appendix
\section{Nonreciprocity and the Pareto interval for unequal losses}
\label{app:unequal_NR}
We show that perfect nonreciprocity is optimal for neither storage nor spectral decay, and give the condition under which storage and decay compete.

\paragraph*{Perfect nonreciprocity.}
At $|J|=r$ the backward coupling vanishes, so the drift eigenvalues are $-\gamma_a$ and $-\gamma_b$, and
\begin{equation}
s(r)=\min(\gamma_a,\gamma_b)<\frac{\gamma_a+\gamma_b}{2}\qquad(\kappa_a\neq\kappa_b).
\label{eq:sNR}
\end{equation}
The slower mode therefore limits the decay. In Ref.~\cite{Zhang2026}, where the product of the two rates is fixed, the slower rate is largest when they are equal, which is why charging is fastest at the EP. For storage, perfect nonreciprocity is an interior point of the Pareto interval if $|J_{\rm opt}|<r$, that is $(\kappa_a+\Gamma)(\kappa_b+\Gamma)<4\Gamma^2$. At equality, perfect nonreciprocity coincides with the stationary optimum. For \(|J_{\rm opt}|>r\), it lies below the optimum, which then stores more and relaxes faster.

\paragraph*{Existence of the Pareto interval.}
Storage and decay compete only if $|J_{\rm opt}|<|J_{\rm EP}|$. With Eq.~\eqref{eq:unequal_points} this reads
\begin{equation}
\sqrt{\gamma_a\gamma_b}<\frac{\Gamma+\sqrt{\Gamma^2+2(\gamma_a+\gamma_b)^2}}{4},
\label{eq:pareto_condition}
\end{equation}
which reduces to $\kappa<\Gamma$ for equal losses, as in Eq.~\eqref{eq:spectralpareto}.

\section{Locating the three minima in Fig.~\ref{fig:pareto}}
\label{app:constant_minima}
For the dots in Fig.~\ref{fig:pareto} we sample 270 equally spaced values of $|J|$ in $[0.001,0.14]$ and retain those that reach the target. For the three markers we use a separate scan of 6001 values to bracket the minima, then solve for zeros of the derivatives along the first-passage curve. Since $|\beta(T_\star;|J|)|$ equals the target for every $|J|$, differentiating this condition and Eq.~\eqref{eq:constant_balance} with respect to $|J|$ gives, at a crossing with $\partial_t|\beta|>0$,
\begin{equation}
\begin{aligned}
T_\star'&=-\frac{\partial_{|J|}|\beta|}{\partial_t|\beta|},\qquad
\I_\star'=\partial_{|J|}\I+\partial_T\I\,T_\star',\\
\D_{\rm loss}'&=\I_\star'-\frac{d}{d|J|}|\alpha(T_\star)|^2,
\end{aligned}
\label{eq:constant_minima}
\end{equation}
where primes denote derivatives with respect to $|J|$ along the first-passage curve and all quantities are evaluated at $T_\star(|J|)$. We check that each derivative changes from negative to positive and compare the minima with the reachable endpoints. We also integrate the equations of motion and the loss rate independently at the marked couplings.

Table~\ref{tab:constant_minima} lists these values for the three markers.
\begin{table}[tbp]
\caption{\label{tab:constant_minima}Coupling, first-passage time, net input, residual charger occupation, and total loss for each marker of Fig.~\ref{fig:pareto}, which satisfy Eq.~\eqref{eq:constant_balance}. The units are those of Fig.~\ref{fig:pareto}.}
\begin{ruledtabular}
\begin{tabular}{clccccc}
Panel & Marker & $|J|/\Gamma$ & $T_\star$ & $\I_\star$ & $n_a(T_\star)$ & $\D_{\rm loss}(T_\star)$\\
\hline
(a) & Star & 0.671 & 86.627 & 1.350 & 0.263 & 0.637\\
 & Triangle & 0.705 & 86.848 & 1.324 & 0.241 & 0.633\\
 & Diamond & 0.767 & 88.768 & 1.302 & 0.202 & 0.650\\
\hline
(b) & Star & 2.407 & 25.792 & 0.123 & 0.018 & 0.065\\
 & Triangle & 2.527 & 25.927 & 0.119 & 0.015 & 0.064\\
 & Diamond & 2.644 & 26.493 & 0.118 & 0.012 & 0.066\\
\end{tabular}
\end{ruledtabular}
\end{table}
Equation~\eqref{eq:constant_minima} also explains why the loss is already increasing at the diamond. There $\I_\star'=0$, so $\D_{\rm loss}'=-d|\alpha(T_\star)|^2/d|J|$. The residual charger occupation decreases with $|J|$ along the frontier, as Table~\ref{tab:constant_minima} shows, so the loss must increase.

\section{Variational bound and coherent approach to the infima}\label{app:patch}
\subsection{Optimal trajectory and the excess input } 
\label{app:variational_gap}

We derive Eq.~\eqref{eq:gap} without assuming that any chosen $B(t)$ or correlation is dynamically attainable. For an admissible trajectory, let $B_f=B(T)$ and define
\begin{equation}
\begin{aligned}
\mathcal P(t)={}&2\gamma_a(n_a-X^2-Y^2)+2\gamma_a(Y-Y_*)^2\ge0,\\
\mathcal F[B]={}&c\int_0^T(\dot B^2+\nu^2B^2)\,dt.
\end{aligned}
\label{eq:app_gap_functional}
\end{equation}
Using $\nu^2=q^2+2\Delta/(c\gamma_a)$, as follows from Eq.~\eqref{eq:nu}, we expand the last two terms of Eq.~\eqref{eq:loss_squares}:
\begin{equation}
\begin{aligned}
&c\int_0^T(\dot B+qB)^2\,dt
+\frac{2\Delta}{\gamma_a}\int_0^T B^2\,dt\\
&\quad=\mathcal F[B]+2cq\int_0^T B\dot B\,dt\\
&\quad=\mathcal F[B]+cqB_f^2.
\end{aligned}
\label{eq:app_gap_boundary}
\end{equation}
The last equality uses $B(0)=0$ and $d(B^2)/dt=2B\dot B$ almost everywhere. The excitation balance in Eq.~\eqref{eq:balance} thus reads
\begin{equation}
\I(T)={}n_a(T)+(1+cq)B_f^2+\int_0^T\mathcal P(t)\,dt+\mathcal F[B].
\label{eq:app_gap_input}
\end{equation}
To find a candidate minimizing $\mathcal F[B]$, fix the endpoints $B(0)=0$ and $B(T)=B_f$.
For a variation $B+\eta\,\delta B$ with $\delta B(0)=\delta B(T)=0$, the first variation is
\begin{equation}
\begin{aligned}
\left.\frac{d\mathcal F[B+\eta\,\delta B]}{d\eta}\right|_{\eta=0}
&=2c\int_0^T(\dot B\,\delta\dot B+\nu^2B\,\delta B)\,dt\\
&=2c\int_0^T(\nu^2B-\ddot B)\,\delta B\,dt,
\end{aligned}
\label{eq:app_firstvariation}
\end{equation}
where the second line is obtained for a smooth candidate by integration by parts. This is the standard fixed-endpoint variational calculation~\cite{GelfandFomin}. Its stationary solution obeys $\ddot B_*=\nu^2B_*$ and the two fixed endpoints, giving Eq.~\eqref{eq:trajectory}. It is nonnegative, so it is also a candidate for the constrained problem $B\ge0$.

To prove global minimality and derive the gap, let now $\delta B=B-B_*$ for an arbitrary admissible trajectory. Expanding the squares gives
\begin{equation}
\begin{aligned}
\mathcal F[B]-\mathcal F[B_*]
={}&c\int_0^T\bigl[(\delta \dot B)^2+\nu^2(\delta B)^2\bigr]\,dt\\
&+2c\int_0^T(\dot B_*\,\delta \dot B+\nu^2B_*\,\delta B)\,dt.
\end{aligned}
\label{eq:app_gap_expansion}
\end{equation}
The second integral vanishes exactly:
\begin{equation}
\begin{aligned}
&\int_0^T(\dot B_*\,\delta \dot B+\nu^2B_*\,\delta B)\,dt\\
&\quad=\bigl[\dot B_*\,\delta B\bigr]_0^T+\int_0^T(\nu^2B_*-\ddot B_*)\,\delta B\,dt=0.
\end{aligned}
\label{eq:app_variation}
\end{equation}
Here $\delta B$ is absolutely continuous, $\dot B_*$ is smooth, and $\delta B$ vanishes at both endpoints. Since $c>0$ and $\nu^2>0$, the remaining quadratic terms are nonnegative and vanish only for $\delta B=0$. This proves that $B_*$ is the unique global minimum of the scalar functional in the stated class. Using $\ddot B_*=\nu^2B_*$,
\begin{equation}
\begin{aligned}
\mathcal F[B_*]&=c\int_0^T(\dot B_*^2+B_*\ddot B_*)\,dt\\
&=c[B_*\dot B_*]_0^T\\
&=c\nu\coth(\nu T)B_f^2.
\end{aligned}
\label{eq:app_gap_value}
\end{equation}

Substituting Eqs.~\eqref{eq:app_gap_expansion}--\eqref{eq:app_gap_value} into Eq.~\eqref{eq:app_gap_input}, with $B_f^2=n_b(T)$ and $Q$ defined in Eq.~\eqref{eq:Q}, gives Eq.~\eqref{eq:gap},
\begin{align}
\I(T)-Q\,n_b(T)&=n_a(T)+\int_0^T\mathcal P\,dt
\label{eq:gap_compact}\\
&\quad+c\int_0^T\bigl[(\dot B-\dot B_*)^2+\nu^2(B-B_*)^2\bigr]dt,
\nonumber
\end{align}
where $n_a$, $X$, and $Y$ in $\mathcal P$ are those of the actual state of the protocol. Each term on the right-hand side is nonnegative: $n_a(T)\ge0$, $\mathcal P\ge0$ because $n_a\ge X^2+Y^2$ by Eq.~\eqref{eq:constraints}, and the last integral is a sum of squares. Hence $\I(T)\ge Q\,n_b(T)$ for every protocol, without assuming that any of these terms vanishes. 
Approaching the bound requires all the nonnegative contributions on the right-hand side to tend to zero. For product coherent states, the first correlation penalty vanishes identically, while the second vanishes for $Y=Y_*$ of Eq.~\eqref{eq:cq}. The explicit smooth sequence constructed in Sec.~\ref{sec:coh_sharp} and
Appendix~\ref{app:explicit_sequence} satisfies both endpoint conditions and approaches the bound, as demonstrated in Eq.~(C26).

\subsection{Explicit coherent realization and consistency with the full dynamics}
\label{app:coherent_consistency}

The fixed-endpoint minimizer of Eq.~\eqref{eq:trajectory} determines a lower bound before its dynamical attainability has been established. We now construct regular coherent protocols that approach this bound and verify their consistency with the full master equation. The construction assumes the vacuum initial state
and vacuum reservoirs of the model, a static coupling, and no restriction on
the coherent-drive amplitude or its time derivative.

We use the forward coupling $r+iJ^*=g\,e^{i\phi}$ of the main text, with $g>0$. The battery amplitude equation in Eq.~\eqref{eq:mean} gives
\begin{equation}
\alpha=-\frac{\dot\beta+(\gamma_b+i\delta_b)\beta}{ge^{i\phi}}.
\label{eq:verify_eliminate}
\end{equation}
Substitution into the charger equation then yields the exact relation
\begin{equation}
\begin{aligned}
ige^{i\phi}\Es^*={}&\ddot\beta+
[\gamma_a+\gamma_b+i(\delta_a+\delta_b)]\dot\beta\\
&+[(\gamma_a+i\delta_a)(\gamma_b+i\delta_b)-(r+iJ)(r+iJ^*)]\beta.
\end{aligned}
\label{eq:verify_second_order}
\end{equation}
Thus specifying a twice differentiable battery amplitude with compatible initial conditions fixes both the charger amplitude and the required coherent drive. The two amplitude equations hold identically by construction.

For a product coherent state, Eq.~\eqref{eq:loss} gives the total excitation-loss rate
\begin{equation}
\begin{aligned}
\mathcal L
&=2\gamma_a|\alpha|^2+2\gamma_b|\beta|^2
+4r\operatorname{Re}(\beta^*\alpha)\\
&=2\gamma_a\left|\alpha+\frac r{\gamma_a}\beta\right|^2
+\frac{2\Delta}{\gamma_a}|\beta|^2.
\end{aligned}
\label{eq:verify_loss_direct}
\end{equation}
Set
\begin{equation}
\begin{aligned}
\omega_*&=-\delta_b+\frac{r\,g\sin\phi}{\gamma_a},\\
\tilde\gamma_\ell&=\gamma_\ell+i(\omega_*+\delta_\ell),\quad \ell=a,b,\\
\beta(t)&=e^{i(\theta_0+\omega_*t)}z(t).
\end{aligned}
\label{eq:verify_rotation}
\end{equation}
Substituting Eq.~\eqref{eq:verify_eliminate} and using $\tilde\gamma_b-r\,g\,e^{i\phi}/\gamma_a=q$, the loss becomes
\begin{equation}
\mathcal L
=c|\dot z+qz|^2+\frac{2\Delta}{\gamma_a}|z|^2,
\label{eq:verify_complex_loss}
\end{equation}
where $c$ and $q$ are defined in Eq.~\eqref{eq:cq}.
For \(z(0)=0\) and \(z(T)=B_f\), integration gives
\begin{equation}
\int_0^T\mathcal L\,dt
=c\int_0^T(|\dot z|^2+\nu^2|z|^2)\,dt+cqB_f^2,
\label{eq:verify_complex_functional}
\end{equation}
with $\nu$ given by Eq.~\eqref{eq:nu}.
The real and imaginary parts have the same quadratic variational functional. Choosing $\theta_0$ so that $z(T)=B_f$ is real, the imaginary part has zero endpoints and is minimized by zero. The real part has the unique minimizer $B_*$ found in Appendix~\ref{app:variational_gap}. Thus $z_*(t)=B_*(t)=B_f\sinh(\nu t)/\sinh(\nu T)$.
The phase of the corresponding interior battery amplitude is therefore
explicitly
\begin{equation}
\theta_*(t)=\theta_0+\omega_* t.
\label{eq:verify_interior_phase}
\end{equation}
In particular, on resonance, which implies (but is not equivalent to) $\delta_b=0$, and for $J=i|J|$, which makes the phase $\phi$ of $r+iJ^*=g\,e^{i\phi}$ vanish, one has $\omega_*=0$.
Writing $C_0=B_f/\sinh(\nu T)$ and choosing $\theta_0=\pi/2$,
the interior expressions reduce to
\begin{equation}
\begin{aligned}
\beta_*(t)&=iC_0\sinh(\nu t),\\
\alpha_*(t)&=-\frac{iC_0}{r+\lvert J\rvert}
[\nu\cosh(\nu t)+\gamma_b\sinh(\nu t)],\\
\Es_*(t)&=\frac{C_0(\gamma_a+\gamma_b)}{r+\lvert J\rvert}
\left[\nu\cosh(\nu t)+\frac{\nu^2}{\gamma_b}\sinh(\nu t)\right],\\
\end{aligned}
\label{eq:verify_resonant_interior}
\end{equation}
These expressions are obtained using Eq.~\eqref{eq:optimalphase} and satisfy the two amplitude equations. However,
\(\alpha_*(0)=-iC_0\nu/(r+\lvert J\rvert)\ne0\) for a nonzero target.
The scalar minimizer is consequently not a regular charging trajectory
from joint vacuum. It also leaves a nonzero final charger amplitude.
Regularizing the two endpoints is necessary for simultaneous approach
to the input and dissipation bounds.

\subsection{An explicit smooth sequence satisfying both endpoint conditions}
\label{app:explicit_sequence}
To satisfy the physical endpoints, introduce two polynomial corrections. For an integer $m\ge2$, define
\begin{equation}
\begin{aligned}
F_m&=t\Bigl(1-\frac{t}{T}\Bigr)^m,\qquad G_m=(T-t)\Bigl(\frac{t}{T}\Bigr)^m,\\
z_m(t)&=B_*(t)-\dot B_*(0)\,F_m(t)+\bigl[\dot B_*(T)+\tilde\gamma_b B_f\bigr]G_m(t).
\end{aligned}
\label{eq:verify_sequence}
\end{equation}
Direct differentiation gives
\begin{equation}
\begin{aligned}
z_m(0)&=\dot z_m(0)=0,\\
z_m(T)&=B_f,\quad \dot z_m(T)=-\tilde\gamma_b B_f.
\end{aligned}
\label{eq:verify_endpoints}
\end{equation}
For each fixed $m$, with $\theta_*$ of Eq.~\eqref{eq:verify_interior_phase}, set
\begin{equation}
\begin{aligned}
\beta_m&=e^{i\theta_*}z_m,\\
\alpha_m&=-\dfrac{e^{i(\theta_*-\phi)}}{g}(\dot z_m+\tilde\gamma_b z_m),\\
\Es_m^*&=-\dfrac{ie^{i(\theta_*-\phi)}}{g}
\bigl[\ddot z_m+(\tilde\gamma_a+\tilde\gamma_b)\dot z_m\\
&\hspace{28mm}+(\tilde\gamma_a \tilde\gamma_b-(r+iJ)(r+iJ^*))z_m\bigr].
\end{aligned}
\label{eq:verify_regular_control}
\end{equation}
These amplitudes satisfy both original equations exactly and obey
\(\alpha_m(0)=\beta_m(0)=\alpha_m(T)=0\) and
\(|\beta_m(T)|=B_f\). The drive is smooth on \([0,T]\) for
each finite \(m\). No condition of a vanishing endpoint drive is needed
for this unrestricted-control theorem.

The phase is explicit as well:
\(\theta_m=\theta_0+\omega_* t+\arg z_m\) for \(t>0\).
The phase is well defined for $0<t\le T$ because $\operatorname{Re}z_m>0$ there: $B_*(t)\ge\dot B_*(0)\,t$, $F_m\le t$, and $\operatorname{Re}[\dot B_*(T)+\tilde\gamma_b B_f]=\dot B_*(T)+\gamma_bB_f>0$.

We take the same conditions as after Eq.~\eqref{eq:verify_interior_phase}, namely resonance, $J=i|J|$, and $\theta_0=\pi/2$. Then $z_m$ is real and positive, so the battery phase remains constant, and Eq.~\eqref{eq:verify_regular_control} reduces to

\begin{equation}
\begin{aligned}
\beta_m&=iz_m,\quad
\alpha_m=-i\frac{\dot z_m+\gamma_bz_m}{r+\lvert J\rvert},\\
\Es_m&=\frac{\ddot z_m+(\gamma_a+\gamma_b)\dot z_m+(\Delta+\lvert J\rvert^2)z_m}{r+\lvert J\rvert}.
\end{aligned}
\label{eq:verify_resonant_regular}
\end{equation}
The derivatives of $F_m$ and $G_m$ needed in Eq.~\eqref{eq:verify_regular_control} follow directly from Eq.~\eqref{eq:verify_sequence}.

\subsection{Correlation equations and the full quantum state}
\label{app:verify_full_state}

For the coherent drive in Eq.~\eqref{eq:coh}, the adjoint master equation gives, without factorizing the state,
\begin{equation}
\begin{aligned}
\dot c_{ba}={}&[-\gamma_a-\gamma_b+i(\delta_b-\delta_a)]c_{ba}\\
&-(r-iJ)n_a-(r+iJ)n_b-i\Es^*\beta^*.
\end{aligned}
\label{eq:app_correlation}
\end{equation}
For clarity, the adjoint dissipator satisfies
\begin{equation}
\begin{aligned}
\D^\dagger[o](O_1O_2)={}&\D^\dagger[o](O_1)O_2+O_1\D^\dagger[o](O_2)\\
&+[o^\dagger,O_1][O_2,o].
\end{aligned}
\end{equation}
For $O_1=b^\dagger$ and $O_2=a$, the last term vanishes for each of the jump operators $a$, $b$, and $a+b$. This identity and the Hamiltonian commutator give Eq.~\eqref{eq:app_correlation}. Independently, the mean-amplitude equations reproduce it for $c_{ba}=\beta^*\alpha$, $n_a=|\alpha|^2$, and $n_b=|\beta|^2$.
Consistency with the entire state follows without truncating the
moment hierarchy. Let $\hat{\bm v}=(a,b)^\top$ and $\bm\mu=(\alpha,\beta)^\top$, and define the normally ordered centered matrix
\begin{equation}
C_{ij}=\langle(\hat v_j-\mu_j)^\dagger(\hat v_i-\mu_i)\rangle.
\end{equation}
For the passive quadratic Hamiltonian, coherent drive, and annihilation-only loss operators, applying the adjoint generator to $\hat v_j^\dagger\hat v_i$ and subtracting the first-moment product yields
\begin{equation}
\dot C=\mathcal MC+C\mathcal M^\dagger,\quad
\mathcal M=-\begin{pmatrix}
\gamma_a+i\delta_a&r+iJ\\
r+iJ^*&\gamma_b+i\delta_b
\end{pmatrix}.
\label{eq:verify_covariance}
\end{equation}
Here $\mathcal M$ is the drift matrix of Eq.~\eqref{eq:mean}. 
There is no source term: for every pair $O_1=\hat v_j^\dagger$, $O_2=\hat v_i$, the extra dissipator term above vanishes, and the coherent-drive terms cancel upon subtracting the means.
The vacuum initial state has $C(0)=0$, and since Eq.~\eqref{eq:verify_covariance} is linear with no source term, $C(t)=0$ for all $t$.
In particular,
\begin{equation}
\left\langle
(a-\alpha)^\dagger(a-\alpha)
+(b-\beta)^\dagger(b-\beta)
\right\rangle=0.
\end{equation}
The operator inside the expectation is positive and its kernel
is spanned by the single state
\(|\alpha\rangle\otimes|\beta\rangle\).
Consequently the full density operator is $\rho(t)=|\alpha(t)\rangle\langle\alpha(t)|\otimes|\beta(t)\rangle\langle\beta(t)|$. Every moment, including
the separately evolving correlation, is therefore consistent with
the master equation. This conclusion uses the specified Hamiltonian and initial state. Zero reservoir temperature alone does not imply coherence under arbitrary charger controls. Thermal excitation channels would also change the number balance used in the lower-bound argument.

\subsection{Convergence to the sharp infima}
\label{app:verify_convergence}
We now show that the net excitation input $\I_m$ and the dissipated excitation $\D_{{\rm loss},m}$ of the $m$th protocol of Eq.~\eqref{eq:verify_sequence} approach the infima of Eq.~\eqref{eq:joint_infima}, written with $\W_\star/\omega_b=B_f^2$ as in Sec.~\ref{sec:coh_sharp}, as $m\to\infty$.
Let $\delta z_m=z_m-B_*$ be the departure from the optimal trajectory. It vanishes at both endpoints, $\delta z_m(0)=\delta z_m(T)=0$, and $B_*$ obeys $\ddot B_*=\nu^2B_*$, so integrating Eq.~\eqref{eq:verify_complex_functional} by parts leaves only the quadratic terms in $\delta z_m$, which leads to the following deviations from the infima:
\begin{equation}
\begin{aligned}
\I_m-\I_{\min}&=\D_{{\rm loss},m}-\D_{\rm loss,min}\\
&=\frac{2\gamma_a}{g^2}\int_0^T\bigl(|\delta\dot z_m|^2+\nu^2|\delta z_m|^2\bigr)\,dt.
\end{aligned}
\label{eq:verify_gap}
\end{equation}
The first equality also uses \(\alpha_m(T)=0\).
The endpoint functions satisfy
\begin{equation}
\begin{aligned}
\int_0^T(F_m')^2dt&=\int_0^T(G_m')^2dt
=\frac{Tm}{4m^2-1},\\
\int_0^TF_m^2dt&=\int_0^TG_m^2dt\\
&=\frac{2T^3}{(2m+1)(2m+2)(2m+3)}.
\end{aligned}
\label{eq:verify_norms}
\end{equation}
Since
\[
\delta z_m=-\dot B_*(0)\,F_m+\bigl[\dot B_*(T)+\tilde\gamma_bB_f\bigr]\,G_m,
\]
using $|x+y|^2\le2(|x|^2+|y|^2)$ in Eq.~\eqref{eq:verify_gap} proves that the excess input and the excess loss, which are equal by this equation, are $O(m^{-1})$.

We have shown that the deviations of the input and loss from the infima, which arise because the pulses are smoothed near the endpoints, vanish as $m\to\infty$. This does not yet show that the final state has the required form, with $\alpha=0$ and $|\beta|=B_f$. It follows directly from the endpoint conditions. By Eq.~\eqref{eq:verify_endpoints}, $z_m(T)=B_f$ and $\dot z_m(T)=-\tilde\gamma_bB_f$. In Eq.~\eqref{eq:verify_regular_control}, $\alpha_m$ is proportional to $\dot z_m+\tilde\gamma_bz_m$, which therefore vanishes at $T$, while $|\beta_m(T)|=B_f$. Since the state remains a product of coherent states (Appendix~\ref{app:verify_full_state}), the final state is $|0\rangle\otimes|\beta_m(T)\rangle$ for every $m$, and the battery holds exactly the target ergotropy, $\W_b(T)=\omega_bB_f^2=\W_\star$.

The optimal trajectory $B_*$ alone would leave excitation in the charger at $T$. The correction proportional to $G_m$ in Eq.~\eqref{eq:verify_sequence}, which acts only near $t=T$, removes it, and the loss this causes vanishes as $m\to\infty$ by Eq.~\eqref{eq:verify_gap}. Since the battery occupation is fixed at $B_f^2$, the excitation balance of Eq.~\eqref{eq:balance} requires this excitation to return to the drive, where Eq.~\eqref{eq:input} counts it as negative input. Hence $\I_m=B_f^2+\D_{{\rm loss},m}\to QB_f^2=\I_{\min}$, and the useful excitation fraction $\W_\star/(\omega_b\I_m)$ approaches its maximum $1/Q$ of Eq.~\eqref{eq:main_result}.

This approach has a price. Since $F_m''(0)=-2m/T$, the initial drive in Eq.~\eqref{eq:verify_regular_control} grows linearly with $m$, so the infima are approached only with unbounded drive peaks. Moreover, $\alpha_m(T)=0$ gives $d|\beta_m|/dt|_T=-\gamma_bB_f<0$, so the battery holds the target exactly at $T$ and would decrease afterwards. The construction therefore concerns a terminal target, not a first-passage time, and it establishes sharp infima for unrestricted controls, not optima under a finite drive amplitude.
\section{Role of the shared reservoir}
\label{app:reservoir}
Nonreciprocal charging through a shared reservoir was introduced for bosonic batteries in Ref.~\cite{Ahmadi2024}, where it enhances stationary storage compared with reciprocal charging. Here we compare the battery ergotropy with and without the shared reservoir at fixed $J=i|J|$, drive, and local losses, through the difference
\begin{equation}
\delta\W_b(t)=\W_b(t)-\W_b^{(0)}(t),
\label{eq:advantage}
\end{equation}
where $\W_b^{(0)}$ is the ergotropy at $\Gamma=0$. For a constant drive from vacuum, $\W_b(t)=\omega_b|\beta(t)|^2$ with
\begin{equation}
\beta(t)=\frac{i\Es^*(r+|J|)}{\Delta+|J|^2}\left[1-\frac{\lambda_+e^{\lambda_-t}-\lambda_-e^{\lambda_+t}}{\lambda_+-\lambda_-}\right],
\label{eq:beta_general}
\end{equation}
where $\lambda_\pm=-(\gamma_a+\gamma_b)/2\pm\sqrt{|J_{\rm EP}|^2-|J|^2}$ are the drift eigenvalues of Eq.~\eqref{eq:unequal_eigen}. They are complex above the EP, and at the EP the bracket becomes $1-e^{-(\gamma_a+\gamma_b)t/2}[1+(\gamma_a+\gamma_b)t/2]$. In the steady state,
\begin{equation}
\operatorname{sign}\delta\W_b^{\ssub}=\operatorname{sign}\bigl[(2|J|-\kappa_a)(2|J|-\kappa_b)\bigr],
\label{eq:reservoir_sign}
\end{equation}
summarized in Table~\ref{tab:reservoir}. The reservoir helps at weak and strong coupling and hurts in between. For equal losses it never hurts and has no effect only at the dark point. For unequal losses, the stationary optimum lies in the intermediate range, and the best ergotropy of Eq.~\eqref{eq:global} never exceeds the largest ergotropy without the shared reservoir, $\omega_b|\Es|^2/(\kappa_a\kappa_b)$, with equality only for $\kappa_a=\kappa_b$. The reservoir thus moves the optimal coupling rather than raising the optimum.
At short times,
\[
\delta\W_b(t)\approx\frac{\omega_b|\Es|^2\bigl[(r+|J|)^2-|J|^2\bigr]t^4}{4}>0,
\]
because the reservoir adds $r$ to the forward coupling. In the intermediate range, the early advantage therefore turns into a stationary loss during charging.
\begin{table}[tb]
\caption{\label{tab:reservoir}Sign of the stationary reservoir advantage $\delta\W_b^{\ssub}$ at $J=i|J|$ for $\Gamma>0$. For equal losses, $\delta\W_b^{\ssub}\ge0$, with zero only at $2|J|=\kappa$.}
\begin{ruledtabular}
\begin{tabular}{lll}
Coupling & Condition & $\delta\W_b^{\ssub}$\\
\hline
Weak & $2|J|<\min(\kappa_a,\kappa_b)$ & $>0$\\
Intermediate & $2|J|$ between $\kappa_a$ and $\kappa_b$ & $<0$\\
Strong & $2|J|>\max(\kappa_a,\kappa_b)$ & $>0$\\
Boundary & $2|J|=\kappa_a$ or $\kappa_b$ & $=0$\\
\end{tabular}
\end{ruledtabular}
\end{table}

These stationary conditions, the optimal coupling, and the ratio at the nonreciprocal point,
\begin{equation}
\frac{\W_b^{\ssub}}{\W_b^{\ssub(0)}}\bigg|_{|J|=r}=4\left[\frac{\kappa_a\kappa_b+\Gamma^2}{(\kappa_a+\Gamma)(\kappa_b+\Gamma)}\right]^2<4,
\end{equation}
coincide with those found later for weakly driven qubit batteries~\cite{Sreekanth2026}, with the qubit local rates replaced by $\kappa_a$ and $\kappa_b$. There they hold to second order in the drive and only in the steady state. Here they are exact for any drive strength and include the charging dynamics.

\bibliography{References}

\end{document}